\documentclass{article}
\usepackage[T1]{fontenc}
\usepackage{microtype}
\usepackage{graphicx}
\usepackage{booktabs}
\usepackage{amsmath}
\usepackage{amssymb}
\usepackage{xurl}
\usepackage[hypertexnames=false]{hyperref}
\usepackage[preprint]{mlsys2026}
\newcommand{\preprinttitle}{Preserving Optimizer Updates When Experts Move in MoE Training}
\newcommand{\preprintauthors}{Yanming Lai, Yi Qin, Yongxin Hu, Zeyue Wang, Kejin Lu, Fei Yang}
\newcommand{\preprintaffiliation}{Zhejiang Lab}
\newcommand{\preprintcontact}{Fei Yang}
\newcommand{\preprintmail}{yangf@zhejianglab.org}
\newcommand{\preprintbyline}{%
  \begin{center}
  {\normalsize\bfseries \preprintauthors\textsuperscript{\ensuremath{\dagger}}\par}
  \vspace{.25em}
  {\normalsize\itshape \preprintaffiliation\par}
  \end{center}}
\newcommand{\preprintcorrespondence}{%
  \begingroup
  \renewcommand{\thefootnote}{\ensuremath{\dagger}}%
  \footnotetext[0]{\fontsize{8}{10}\selectfont
    Correspondence to: \preprintcontact{}
    \mbox{\textless\href{mailto:\preprintmail}{\texttt{\preprintmail}}\textgreater}.}%
  \endgroup}

\hypersetup{pdftitle={\preprinttitle},pdfauthor={\preprintauthors},pdfsubject={Research preprint on expert-parallel training}}
\mlsystitlerunning{Expert Migration and Optimizer Updates}

\newcommand{\MoveEachASlow}{9.08\%}
\newcommand{\MoveEachBSlow}{10.02\%}

\newcommand{\NormFullPayload}{2.17\,GiB}
\newcommand{\NormPartialPayload}{34.69\,KiB}

\newcommand{\OlmoeNormFullPayload}{10.59\,GiB}
\newcommand{\OlmoeNormPartialPayload}{169.50\,KiB}

\newcommand{\GranitePartialFullDelta}{0.32}

\newcommand{\OlmoePartialFullDelta}{10.24}

\newcommand{\OlmoeMatchedPrice}{+0.99}
\newcommand{\GraniteMatchedPrice}{+0.38}

\begin{document}
\raggedbottom
\twocolumn[
\mlsystitle{\preprinttitle}
\preprintbyline
\mlsyskeywords{Mixture of experts, distributed training, reproducibility, expert parallelism}
\vskip 0.3in
\begin{abstract}
Moving experts between GPUs can change which experts receive tokens
on the next batch, even when the current gradients match bit for bit.
The move changes how GPUs group gradients for global norm clipping.
In one DeepSeek-V2 Base (236B) step on 64 A100s, the FP32 norm
shifted by one unit in the last place. The resulting AdamW update
changed 3.49\% of expert assignments on the next batch. Swapping
only the clipping multipliers made each run reproduce the other's
optimizer state and subsequent routes. On Qwen3-30B-A3B, restoring
the original multiplier recovered the reference routes for 128 updates.
To reproduce an existing run after migration, we preserve token order
and return one FP32 sum of squares per gradient chunk. The original
owner replays the native kernel's additions, and the new owner applies
the resulting scale before AdamW.
On DeepSeek-V2, replay cut clipping traffic from 80.51\,GiB to
1.26\,MiB per update and reduced step time by 5.14\% relative to full
gradient return at the same placement. With planning and both moves,
the 16-step run took 3.96\% longer than the original layout. On one
Qwen3 FineMath window, replay saved 0.36\,s after all costs over
16 calibration and 64 resident updates.
\end{abstract}
]
\preprintcorrespondence

\section{Introduction}
\label{sec:intro}

A placement policy can speed up mixture-of-experts (MoE) training
by spreading busy experts across GPUs
\citep{zhai2023smartmoe,nie2023flexmoe,skiadopoulos2026symi,tan2026placemoe}.
To measure the effect, one can resume a checkpoint twice and run
the same batches under two placements. What if the placements
themselves change which experts become busy?

In two runs of DeepSeek-V2 Base on 64 GPUs, the first batch after
migration produced identical routes, losses and gradients. On the
next batch, 101,181 expert assignments differed. The first discrepancy
appeared after backward. Each GPU summed the squares of its own
gradients for clipping. Moving an expert changed the grouping of
those sums, and rounding changed the multiplier applied to every
gradient before AdamW.

Similar training losses can conceal different routes
\citep{xin2026layout}. For a controlled timing comparison, a change
in routes changes the workload. For debugging, it can prevent a
failure from recurring on the same batch \citep{aithal2026determinism}.
We ask when a run can move experts and still reproduce the updates
that the original program would make on the same GPUs.

\begin{figure*}[t]
\centering
\includegraphics[width=\textwidth]{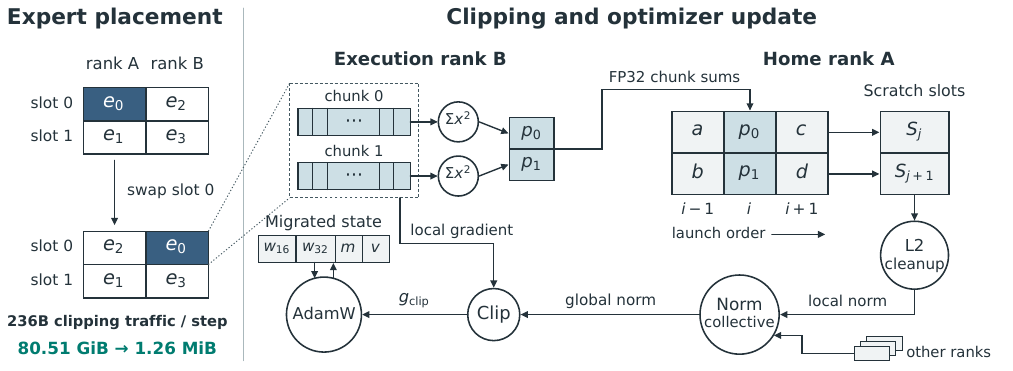}
\caption{Expert $e_0$ moves to rank~B, but its contribution to clipping
keeps its place on rank~A. The exchange preserves slot~0 and carries the
BF16 weights ($w_{16}$), FP32 masters ($w_{32}$) and AdamW moments ($m,v$).
B returns two chunk partials in this example. A adds $p_0$ between $a$
and $c$ in slot $S_j$ and $p_1$ between $b$ and $d$ in slot $S_{j+1}$.
B clips and updates the expert locally. Traffic totals cover all 916
moved experts in the 64-GPU DeepSeek-V2 comparison.}
\label{fig:protocol}
\end{figure*}

\paragraph{Isolating the cause.}
Substituting just the clipping multiplier made each DeepSeek-V2
run reproduce the other's optimizer state and next routes. On a
different allocation the norm changed but the multiplier rounded to
the same value, and the routes agreed (Section~\ref{sec:ds64}).
On Qwen3-30B-A3B, moving experts changed the multiplier in one of the four updates where clipping was active. We followed its effects for 128 updates
(Section~\ref{sec:motivation}).

\paragraph{Preserving the existing computation.}
A new training run can adopt a fixed logical order for clipping.
The existing kernel interleaves
chunks from different tensors, so even an exact sum can give a
different multiplier. We preserve the order of token contributions
and gradient writes, then reconstruct the original additions from
chunk sums (Figure~\ref{fig:protocol}). The new owner updates the
expert locally.

\paragraph{Separating two costs.}
How much does replay save over returning full gradients at a fixed
placement? On 16 A100s it saved 0.68\% and 0.76\% on two Qwen3
windows against the fastest full return in each cycle.
Does migration itself pay off? On FineMath, full return lost
1.74\,s over 64 resident updates while replay saved 0.36\,s.
Neither method recovered the cost of moving over 16 DeepSeek-V2
updates (Sections~\ref{sec:eval-cost} and~\ref{sec:performance}).

\section{Why Expert Placement Changes Clipping}
\label{sec:motivation}

\paragraph{One update, two reduction orders.}
We run Qwen3-30B-A3B-Base on two eight-A100 nodes, with expert
parallelism within each node (EP8) and optimizer state sharded
across nodes (EDP2). In our 64-update migration test,
experts move before update~17 and return
before update~49. To test other migration times, we branched separately
from each native state at which clipping was active (updates 7, 14, 24
and 36). We call the original owner of an expert its \emph{home rank}
and the GPU that currently runs it its \emph{execution rank}. At each
branch, the two layouts agreed on all 30,000 pre-clipping gradient fields.
The native reduction groups these gradients by home rank.
\emph{Physical-order clipping} groups them by execution rank. Each rank
sums locally before the cross-rank reduction.

At update~14 the FP32 norm fell by one unit in the last place (ULP),
from \texttt{0x3f8072e1} to \texttt{0x3f8072e0}.
Both norms $n$ lie just above one, so both runs clipped. The multiplier
$\min(1,1/(n+10^{-6}))$ lies just below one, where FP32 spacing is half
as large. Its stored value rose by two ULPs, from \texttt{0x3f7f1afc}
to \texttt{0x3f7f1afe}. The decision to clip stayed the same, but every
gradient now received a different multiplier.

After AdamW, 1,098 of 30,000 rank-local BF16 weight fields differed.
We count a field once if any element differs. Of these fields, 304
belonged to moved experts, 490 to experts that stayed home and 304 to
the 16 replicas of 19 non-expert parameters. Of 13,414 shards for each
FP32 state variable, 13,168 master shards and 13,354 shards of each
moment differed. The other three branches matched all post-update fields
(Supplementary Table~S1).

\paragraph{Routing on the next batch.}
At update~15 all branches returned to the original placement and
clipping rule. The first four layers selected the same experts for
all 65,536 tokens. In layer~5, five tokens changed their top-eight sets
even though the router weights there were identical on all 16 ranks.
The only router whose BF16 weights had changed was in layer~15.

\begin{figure*}[t]
\centering
\includegraphics[width=0.96\textwidth]{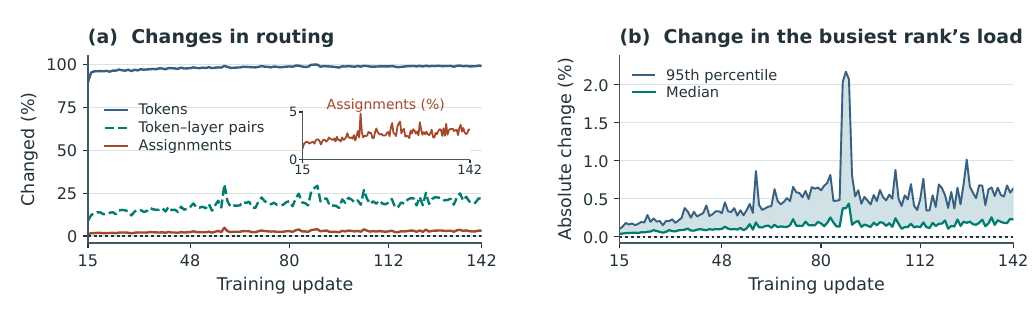}
\caption{Qwen3 after a single change to clipping at update~14.
(a) A replacement counts once per expert assignment, once per affected
token--layer pair or once per affected token across all layers. The inset
expands the assignment curve over the same 128 updates.
(b) The busiest GPU's row count changes much less than the identities of
the selected experts. Each update contributes 96 comparisons (two nodes
and 48 layers) at the original placement. Restoring the native multiplier
at update~14 puts all differences in both panels at zero.}
\label{fig:routing-fork}
\end{figure*}

The apparent size of the effect depends on what we count
(Figure~\ref{fig:routing-fork}). Of 3,145,728 token--layer pairs,
280,780 changed sets, and 95.3\% of those replaced a single expert.
This accounts for 297,759 replacements among 25,165,824 assignments
(1.18\%). Counting each token once across all 48 layers gives 58,841
affected tokens out of 65,536 (89.8\%).

Over the next 128 updates, the 95th percentile of the absolute relative
change in the busiest rank's row count was 0.54\% across node--layer
observations. At update~66 only the reference clipped (norms 4.365
and 0.816), and at update~100 only the perturbed run clipped (0.997
and 1.010). Yet mean training losses were close, 0.746803 and 0.746738,
with a maximum difference of 0.001062 on any batch.

\paragraph{Is the multiplier sufficient to explain the change?}
A third run computed the physical-order norm at update~14 but used the
native multiplier for AdamW. For all 128 subsequent updates, it reproduced
the reference routes and losses. Every gradient probe and optimizer
checkpoint also matched bit for bit. Thus the one change to the
multiplier accounts for the observed routing divergence in this run.

\paragraph{Would the planner choose a different placement?}
We ran the same planner on updates~15--30 from each trace, with identical
coefficients, slot constraints and a 64-update horizon. It chose different
owners for 1,153 of 6,144 layer--expert pairs across 43 of 48 layers.
On the same native routes from updates~31--94, both maps improved on
original ownership. The map fitted to the perturbed trace averaged
0.24\% fewer peak rows and 0.23\% fewer peak remote endpoint rows than
the native fit. We sum layer peaks within each node and update.

To compare this effect with ordinary variation across batches, we repeated
the fit on four disjoint 16-update segments. Changing the branch changed
1,153--1,611 assignments per segment. Changing the segment within the
native run changed 2,892--3,043. On the final 64 native batches, the
effect of changing the branch on modeled peak rows ranged from
$-0.27\%$ to $+0.19\%$. The planner chose different maps, but neither
branch consistently reduced modeled load. The modeled counts do not give elapsed time. For a placement
benchmark, preserving the trajectory holds the input to the planner
fixed even when the losses are close.

\section{What Previous Systems Preserve}
\label{sec:related}

Two choices determine what a migration system must reproduce.
Which GPU owns the optimizer state after a move? Which computation
serves as the numerical reference? Table~\ref{tab:references} separates
these choices. A throughput measurement alone cannot tell us whether
the same logical experts would receive the same tokens at the next step.

\begin{table*}[t]
\centering\small
\caption{Execution changes and numerical references across related MoE and
deterministic training systems.}
\label{tab:references}
\setlength{\tabcolsep}{4pt}
\begin{tabular}{@{}p{0.20\textwidth}p{0.33\textwidth}p{0.415\textwidth}@{}}
\toprule
System & What changes during execution & Reference or outcome evaluated \\
\midrule
PlaceMoE\newline\citep{tan2026placemoe} & Expert placement, replication, and routing to copies. &
Training throughput and communication under different placements. \\
SYMI \citep{skiadopoulos2026symi} & Weights move or replicate while optimizer shards stay in place. &
Step latency and time to a training target with adaptive replication. \\
MoonEP\newline\citep{chen2026moonep} & Redundant copies execute rows and return gradients to the owner. &
Related Megatron virtual-expert tests use tolerances \citep{mcore2026virtualtests}. \\
UniEP \citep{zheng2026uniep} & Token exchange and grouped GEMMs overlap. &
Bitwise forward and backward results of a serial MoE layer. \\
Sonar-MoE \citep{mittal2026sonar} & Expert updates execute during backward. &
Bitwise updates against training with expert-gradient clipping disabled. \\
FlexTrain \citep{cai2026flextrain} & Pipeline degree changes as GPU availability changes. &
Bitwise consistency in its deterministic pipeline-parallel mode. \\
\textbf{This work} & Complete experts and their AdamW state migrate between ranks. &
The original training run, including global clipping, AdamW state and subsequent routing. \\
\bottomrule
\end{tabular}
\end{table*}

\paragraph{Where does the optimizer run?}
FlexMoE moves optimizer state with the expert \citep{nie2023flexmoe}.
SYMI partitions the optimizer statically while moving or replicating
weights \citep{skiadopoulos2026symi}. PlaceMoE optimizes placement,
replication and the assignment of tokens to copies
\citep{tan2026placemoe}. These choices affect how often state crosses
the network. In a Granite control, leaving AdamW at home required
6.75\,GiB over 16 resident updates. Moving it with the expert required
2.81\,GiB for both transfers and 72\,KiB for clipping. Both reproduced
the reference. Moving AdamW used fewer bytes from the seventh
resident update onward. We did not measure a latency crossover
or use replication (Supplementary Section~A).

MoonEP sends rows to redundant experts and reduces their gradients at
the owner \citep{chen2026moonep}. Related Megatron tests compare weight
gradients and optimizer outputs within tolerances
\citep{mcore2026virtualtests}. Such a test leaves open whether the
global clipping multiplier matches bit for bit. We could not assemble
the released transport's \mbox{\texttt{cp.async.bulk}} instruction for the A100
target with CUDA 12.9 \citep{chen2026moonep,nvidia2026ptx}. We therefore
make no speed or numerical comparison with MoonEP.

\paragraph{Which operations must match?}
UniEP preserves the order of tokens in weight-gradient GEMMs and checks
against a serial MoE layer \citep{zheng2026uniep}. Sonar-MoE's bitwise
comparison uses a reference with expert gradient clipping disabled
\citep{mittal2026sonar}. IsoMoE reproduces decoding outputs across CPU
and GPU execution \citep{gu2026isomoe}. Our reference includes backward,
global clipping over expert and dense gradients, and the ensuing AdamW
step. Our interventions on Qwen3 and DeepSeek-V2 isolate the effect
of this reduction across layers.

\paragraph{Canonical or native order?}
EasyScale and FlexTrain address elasticity in data and pipeline
parallelism \citep{li2023easyscale,cai2026flextrain}. We keep the rank groups fixed and ask how to reproduce the
arithmetic within each group. Rounding points also matter in CPU
replay of GPU arithmetic \citep{badash2026hawkeye}.

A new run could sum contributions in logical expert order, with
a fixed reduction within each expert and for dense gradients.
Order-independent accumulation is another option
\citep{demmel2016reproblas,ahrens2020repro}. For our 916 moved,
unsharded DeepSeek-V2 experts, a canonical scheme returning one FP32
sum per expert would send just 3,664 bytes per update. This counts
only those scalar payloads. We did not time such a scheme.

The distinction is observable. On an eight-GPU DeepSeek-V2 batch,
rounding the norm once from the exact sum of squares gave a value
one ULP below the training kernel's result and changed the applied
multiplier (Supplementary Section~A). A canonical rule can keep
future placements consistent with each other. Reproducing the
existing run requires matching its rounding decisions.

\section{Expert Migration with Native-Order Clipping}
\label{sec:method}

Consider one MoE layer with $E$ experts on $P$ expert-parallel (EP)
ranks and $q=E/P$ slots per rank. Expert $e$ starts on home rank
$h(e)=\lfloor e/q\rfloor$ in slot $u(e)=e\bmod q$. Its execution rank
$\pi(e)$ may change, but its local slot stays fixed. For each slot,
$\pi$ permutes the $P$ experts across ranks. A given pair of ranks can
therefore exchange $q$ of the $q^2$ possible expert pairs. We keep the
router's logical expert IDs and probabilities throughout the move.

Three orders matter. The dispatcher must preserve the order of rows
within an expert and of contributions to a token. Backward must write
each gradient on the same side of bucket scaling as before. Finally,
the norm kernel must combine contributions in the order in which the
home rank would have seen them.

\subsection{Logical token order and gradient writes}
\label{sec:rows}

The native dispatcher sorts each expert's rows by source rank and then
by local offset. Moving a contiguous segment preserves that order but
changes its starting address. Let $a_e$ be the start of expert $e$'s
logical segment and $b_e$ its start in the packed buffer for the new
layout. We translate logical row $r$ to $b_e+(r-a_e)$ in the row map.
This avoids a second gather on the Qwen3 path. The inverse permutation
and backward pass visit the same logical entries in the original order,
so each token's weighted sum keeps its original sequence of additions.
If a receive buffer fills, the transport grows it without dropping rows.

Distributed data parallelism (DDP) scales a bucket at a particular point
in backward. If a gradient write crosses that point, it can miss the
scale or receive it twice. On OLMoE a cross-slot exchange changed 118
first-projection (FC1) gradients. Half grew by about $8\times$ and half
shrank by the same factor. The loss and second-projection (FC2) gradients
still matched. These ratios are consistent with eight-way bucket scaling.

Keeping the slot fixed preserved the write schedule in the tested
layouts. We repeat the gradient probes when bucket
boundaries change. On Granite, increasing the number of expert buckets
per rank from four to eighteen preserved agreement for the tested moves.

\paragraph{What does the slot restriction cost?}
Only 6.25\% of Qwen3's cross-rank pairs share a slot. In an offline
search with one swap per layer, summed peak rows on the next 64
batches fell by 4.99\% with this constraint and 5.27\% without it.
The gap gives no bound on step time or on the cost of restricting
multiple swaps (Supplementary Section~C).

\subsection{Replaying the native clipping norm}
\label{sec:norm}

Transformer Engine 2.20.2 splits the rank's ordered list of nonempty
gradients into chunks of at most 65,536 elements
\citep{te2026l2,te2026apply}. A CUDA block reduces one chunk to an FP32
sum of squares. Its block index selects a scratch slot shared across
kernel launches. After the last launch, a cleanup kernel reduces the
slots and takes the square root. Migration can change which other
chunks contribute to a given slot, even when no gradient changes.

\paragraph{A counterexample with two chunks.}
Suppose the first two slots hold $4$ and $0$. Let $h=2^{-22}$ and give
the next tensor chunk sums $(h,2h)$ or $(2h,h)$. Both tensors have the
same exact sum of squares, $3h$. But the FP32 spacing at $4$ is $2h$.
Adding $h$ first to the slot holding $4$ rounds back to $4$, whereas
adding $2h$ advances it by one ULP. After cleanup the two norms are
$2$ and $2+h$. The stock kernel on an A100 returned those values while
reporting identical per-tensor norms (Supplementary Section~A). A message
containing only the tensor norm cannot distinguish these inputs.

\paragraph{Chunk-partial replay.}
Algorithm~\ref{alg:replay} records how the home rank would assign
each chunk to a launch $i$ and scratch slot $j$. A launch ends after
320 blocks, after its 110th tensor or at the end of the list.
A tensor spanning two launches counts toward both. We reuse the
table while the layout, gradient order and shard lengths stay fixed.

\begin{algorithm}[t]
\caption{Native-order clipping on each rank}
\label{alg:replay}
\footnotesize
\begin{algorithmic}[1]
\STATE \textbf{At installation} \quad Clear table $T$.
\FOR{chunk $c$ in the home rank's native gradient order}
  \STATE $(i,j)\gets$ native launch and block index of $c$
  \STATE $T[i,j]\gets$ local or receive-buffer address of $c$'s sum
\ENDFOR
\STATE \textbf{At each update} \quad Compute local FP32 chunk sums.
\STATE Send sums for moved shards to their home ranks.
\FOR{each slot $j$ in parallel within one CUDA block}
  \STATE $S_j \gets 0$
  \FOR{occupied $T[i,j]$ in increasing launch order $i$}
    \STATE $S_j \gets \mathrm{fl}_{32}(S_j+\mathrm{load}(T[i,j]))$
  \ENDFOR
\ENDFOR
\STATE Apply native cleanup, norm collective and clipping rule.
\STATE Scale gradients and run AdamW at the execution rank.
\end{algorithmic}
\end{algorithm}

We enable per-tensor output in the native kernel and read the
chunk sums from its workspace. On Qwen3 and distributed DeepSeek-V2,
one EP all-to-all returns the moved sums. Dense gradients stay local.
A single CUDA block at each home rank assigns one thread to each
slot. At every occupied entry the two addends match those of the
original launch, provided the partials match bit for bit. Induction
over launches gives identical final slots. We invoke the stock kernel
with one zero contribution to reuse its cleanup and square root.
The original collective and clipping formula then give the same scale.

For a moved FP32 gradient shard of $n$ elements, the message shrinks
from $4n$ to $4\lceil n/65{,}536\rceil$ bytes. An unsharded OLMoE expert
has 64 FC1 and 32 FC2 chunks, so it sends 384 bytes per update. With
expert data parallelism (EDP), we count each nonempty reduced shard
separately.

\paragraph{When does reduction order matter?}
We reversed the launch order within each slot while holding the partials
and slot assignments fixed. At Qwen3 updates 7, 14, 24 and 36, this
changed 4,256--4,341 of 5,120 eligible slots and shifted local norms by
one ULP on 5, 3, 5 and 6 ranks, respectively. All four global norms and
AdamW states still matched. Regrouping gradients by execution rank did
change the multiplier at update~14. Preserving launch order is sufficient
for matching the reduction, although some perturbations round away.

\subsection{State migration and placement cost}
\label{sec:placement}

At an update boundary we wait for outstanding EP consumers and parameter
gathers. Each moved expert carries BF16 weights, an FP32 master and
two FP32 AdamW moments (14 bytes per unsharded parameter). Under EDP,
each replica sends its BF16 weights and its own FP32 slices. Within a node, we stage each cycle in a CUDA IPC buffer before
overwriting destinations. A fence releases the buffer. For DeepSeek-V2
we pack both matrices and their state by destination and run an
all-to-all per layer across 16 ranks. Idle ranks pass zero counts.
The inverse permutation returns the state home.

\paragraph{Placement planner and break-even model.}
The Qwen3 planner scores a placement for a specified number of
updates. For the 64-GPU experiments we instead select swaps from
row counts alone (Supplementary Section~F). Over a calibration window, let $N_{t\ell se}$ count rows sent from source
rank $s$ to expert $e$ at update $t$, layer $\ell$. Let $\pi_\ell$ assign experts to ranks in
layer $\ell$. Rank $r$ receives
\[
  L_{t\ell r}(\pi) =
       \sum_s \sum_{e\colon \pi_\ell(e)=r} N_{t\ell se}
\]
rows. Let $U_{t\ell r}$ and $V_{t\ell r}$ count the cross-rank rows it sends
and receives. We estimate the layer cost as
\[
\begin{aligned}
C_\ell(\pi) = \operatorname{mean}_t\big[
   &a\,\max_r L_{t\ell r}(\pi) \\
   &+ b\,\max_r \max(U_{t\ell r},V_{t\ell r})
   \big] + \frac{d\,M_\ell(\pi)}{W}.
\end{aligned}
\]
$M_\ell$ denotes the largest migration volume on any rank, $W$ the
expected number of resident updates, and $a,b,d$ convert rows and
bytes to time. We take the maximum before averaging so that the busiest
rank can change between observations. Starting at home, the planner
applies the same-slot swap that most reduces $C_\ell$ until no further
swap improves the score.

For Qwen3, each of two nodes contributes a separate observation at
each of 16 calibration updates. We rank maps using assumed rates of
150\,TFLOP/s for compute, 220\,GB/s for dispatch and 125\,GB/s for
state transfers, charging both directions over $W=64$. The prefitted
map moves 2,159 layer--expert pairs. For the online tests we refit
on the 16 batches immediately preceding each window.

Over $W$ resident updates with latencies $t_i^{\mathrm{ref}}$ (native) and
$t_i^{\mathrm{res}}$ (relocated, including chunk replay), the net saving is
\[
  \sum_{i=1}^W(t_i^{\mathrm{ref}}-t_i^{\mathrm{res}})
        - C_{\mathrm{enter}} - C_{\mathrm{restore}} - C_{\mathrm{plan}}.
\]
$C_{\mathrm{enter}}$ and $C_{\mathrm{restore}}$ include boundary
synchronization and buffer growth. Prefitted blocks exclude
$C_{\mathrm{plan}}$. Online episodes also time route capture,
serialization, fitting and shard registration. Moving every update
passed the numerical checks on two OLMoE windows but raised step
time by \MoveEachASlow{} and \MoveEachBSlow{}. The baseline used
the fastest exact combination of a streaming multiprocessor (SM)
transport and a ReduceScatter schedule on a separate prefix
(Supplementary Section~C).

\subsection{Sufficiency under a fixed rank group}
\label{sec:argument}

The reference run fixes the checkpoint, token stream, random streams,
rank groups, kernels and collective order. Suppose the logical state
matches at the start of an update. If the row order, expert arithmetic,
backward sums, gradient writes and bucket scaling match, then so do the
pre-clipping gradients. Replay supplies the same multiplier. With the
same counters, hyperparameters and step-skipping decisions, AdamW
produces identical weights and moments. Bitwise state transfers preserve
this equality at the next boundary. The following case shows why equal per-expert outputs alone
do not establish this condition.

\paragraph{When the gradients already differ.}
A Hugging Face process split DeepSeek-V2 Base (236B) by layer
across eight A100s. Moving 448 experts reordered four matching BF16
contributions to the MoE input gradient in layer~59. By the end of
backward, 84.67\% of gradient elements differed. The distance between
the resulting BF16 weight vectors on the moved experts was 8.48\% of
the reference update norm. Restoring the order of addition in 56
layers recovered every gradient on one batch and reproduced AdamW
step~2 offline. The backward timings could not isolate the cost of
the hooks (Supplementary Section~E).

\paragraph{What the runtime checks.}
Before copying, the installer verifies the permutation, slots, shapes,
shard intervals, bucket metadata, optimizer groups and counters. Under
EDP every replica uses the same permutation and the same logical
ReduceScatter order. A different kernel may change chunk sizes, launch limits or
cleanup arithmetic. We must then check the table against that kernel,
repeat native runs and compare gradients and optimizer states through
migration and return. The installer cannot infer this equivalence
from tensor metadata.

\section{Evaluation}
\label{sec:evaluation}

\subsection{Workloads and measurements}

\begin{table*}[t]
\centering\footnotesize
\caption{Principal Megatron configurations. Each row counts only routed
layers and experts. Top-$k$ gives the number selected per token per
routed layer. TP, PP, EP and EDP denote tensor, pipeline, expert and
expert data parallelism. Each sequence contains 4,096 tokens.}
\label{tab:models}
\setlength{\tabcolsep}{4pt}
\begin{tabular*}{\textwidth}{@{\extracolsep{\fill}}lrrrrrrrrr@{}}
\toprule
Model & MoE layers & Experts/layer & Top-$k$ & GPUs & TP & PP & EP & EDP & Tokens/step\\
\midrule
OLMoE-1B-7B-0924 & 16 & 64 & 8 & 8 & 1 & 1 & 8 & 1 & 65,536\\
Granite-3.1-1B-A400M-Base & 24 & 32 & 8 & 8 & 1 & 1 & 8 & 1 & 65,536\\
DeepSeek-V2-Lite (16B) & 26 & 64 & 6 & 16 & 1 & 1 & 8 & 2 & 65,536\\
Qwen3-30B-A3B-Base & 48 & 128 & 8 & 16 & 1 & 1 & 8 & 2 & 65,536\\
DeepSeek-V2 Base (236B) & 59 & 160 & 6 & 64 & 8 & 4 & 16 & 1 & 8,192\\
\bottomrule
\end{tabular*}
\end{table*}

\paragraph{Training setup.}
Table~\ref{tab:models} summarizes the five models. Each node has eight
A100-SXM4-80GB GPUs. On DeepSeek-V2 Base \citep{deepseek2024v2},
each pipeline stage spans two nodes with two data replicas and
one EP group. Megatron Core uses a DeepSeek-V2 router adapter,
Transformer Engine's fused token permutation and grouped GEMMs.
Each replica processes one sequence per update.

On OLMoE, Granite, DeepSeek-V2-Lite and Qwen3
\citep{muennighoff2025olmoe,ibm2024granite,deepseek2024lite,qwen2025qwen3},
EP groups stay within a node. At EDP2, corresponding ranks on two
nodes shard expert AdamW state. We also test two-node Granite at
EP8/EDP2 and EP2/EDP4. All models use BF16 weights, FP32 gradients,
masters and AdamW moments, and a global clipping threshold of 1.0.
Inputs come from FineMath-4+ and FineWeb-Edu
\citep{benallal2025smollm2,penedo2024fineweb}, with additional
checks on WikiText-2 and WikiText-103 \citep{merity2017wikitext}.

\paragraph{Numerical reference.}
We compare each run with native NCCL in the same Megatron build, from
the same converted checkpoint, optimizer state and batches. We compare
losses and norms at every audited step, complete pre-clipping gradients
at designated probes, and all logical weights, masters, moments and
step counters at checkpoints. Each gradient probe covers all elements of one
backward pass. Supplementary Section~A
reports separate forward checks on Granite and V2-Lite.

\subsection{Numerical checks across placements}
\label{sec:eval-num}

\paragraph{Isolating changes to AdamW.}
On OLMoE, changing just the order of the per-token sum changed 12 BF16
words on each of two inputs. Changing the local slot affected FC1
gradients (Section~\ref{sec:rows}). Changing only the clipping order
left both complete gradient probes intact. At update~2 the norm shifted
by one ULP, changing the multiplier, FP32 masters and moments. The loss
first differed at update~3. Native-order replay restored agreement.

We repeated the clipping test at 36 saved pre-update states from OLMoE
and Granite across three corpora. For each state we ran physical-order
clipping, full-gradient return and chunk replay at the same placement
and on the same batch, then reversed their order (216 complete updates
with profiling off). Physical-order clipping shifted the norm by one ULP
in 15 of 36 cases. In 12, the applied multiplier and AdamW state also
changed. In three, the multiplier rounded to the same value. Relative
to physical-order clipping, the median cost of replay was
\OlmoeMatchedPrice{}\,ms on OLMoE and \GraniteMatchedPrice{}\,ms on
Granite (Supplementary Figure~S1).

\paragraph{Multi-step agreement.}
On one node, migrated OLMoE and Granite runs matched
both complete gradient probes, 64 losses and norms, nine logical state
digests and the final AdamW bytes. A longer Granite run matched through
256 updates, 16 optimizer checkpoints and three round trips. On two-node
Granite at EDP2, full-gradient return and replay both matched the
64-update reference.

On two nodes, replay matched all 64 losses and norms and all five
checkpoints on Qwen3 and V2-Lite. Each gradient probe checked 30,000
and 11,008 fields, respectively. The two Qwen3 probes used different
batches at the same initial state. Physical-order clipping changed
AdamW in one of four Qwen3 forks and none of three V2-Lite forks.
Replay matched all seven (Supplementary Section~A).

\subsection{Can one scalar change routing on 64 GPUs?}
\label{sec:ds64}

\paragraph{Separating two changes in order.}
We selected 458 pairs of DeepSeek-V2 experts from the first FineMath
batch and exchanged them across nodes within each pipeline stage.
Every branch started just after the first AdamW update. Two runs at
the original placement agreed bit for bit at updates 2--4. We matched
shards by logical expert and parameter before comparing their bytes.
One differing element suffices to mark a shard as changed.

Moving the experts and permuting their router columns into physical
order changed the loss at update~2 from
1.151464 to 1.151111. Every one of the 24,688 FP32 gradient shards
differed. Translating row addresses to preserve the order of the
per-token sum recovered all gradients at updates 2 and~3. At update~3
the physical-order norm rose by one ULP and the multiplier fell by
one. This changed 9,337 BF16 weight tensors and 22,768 master shards.
At update~4 all gradient shards differed again.

With the same row translation, either returning full gradients for
clipping or replaying their chunk sums reproduced every audited
gradient, loss, norm, multiplier and AdamW state at updates 2--4.

\begin{table}[t]
\centering\footnotesize
\caption{DeepSeek-V2 on an independent 64-GPU allocation. We exchange only
the multiplier at update~2. Counts compare BF16 weight tensors after
that update and logical expert choices at update~3 with the original
run. All branches preserve logical row order.}
\label{tab:scale-exchange}
\setlength{\tabcolsep}{3pt}
\begin{tabular}{@{}lrrr@{}}
\toprule
& \shortstack[r]{Applied\\multiplier} & \shortstack[r]{Changed\\tensors}
& \shortstack[r]{Replaced\\choices} \\
\midrule
Original & 0.4296130836 & 0 & 0 \\
Moved & 0.4296131432 & 12,883 & 101,181 \\
\midrule
Moved, original scale & 0.4296130836 & 0 & 0 \\
Original, moved scale & 0.4296131432 & 12,883 & 101,181 \\
\midrule
Moved, chunk replay & 0.4296130836 & 0 & 0 \\
\bottomrule
\end{tabular}
\end{table}

\paragraph{Exchanging the two multipliers.}
On another allocation, we chose the first update at which the applied
multipliers differed, before inspecting the next batch's routes.
At update~2 the loss, logical routes and all pre-clipping gradients
matched. The norm fell from 2.3276748657 to 2.3276746273, one ULP.
The multiplier rose by two ULPs (Table~\ref{tab:scale-exchange}).
AdamW produced different values in 12,883 of 30,432 BF16 tensors
and in every shard of both moments.
On the next batch, 101,181 of 2,899,968 top-six assignments changed
(3.49\%). For each token at each layer, we count one replacement for
each member of the original six absent from the new set. At least
one choice changed for 65,551 of 483,328 token--layer pairs.

We left each reduction intact and substituted the other run's
multiplier just before scaling the gradients at update~2. Each branch
then reproduced the other run's updated weights, FP32 masters and
moments bit for bit. At update~3 it also reproduced the other run's
expert sets, loss and gradients. Chunk replay matched the original
run throughout updates 2--4 without any substitution.

On a third allocation the norm fell by one ULP at update~3, but both
multipliers rounded to 0.5728384852. No assignments changed at
update~4. The 3.49\% quantifies the effect of one observed event.
Its frequency over a training run remains unknown.

\subsection{Full-update cost of native-order clipping}
\label{sec:eval-cost}

For Qwen3 and DeepSeek-V2 Base we compare two ways of reproducing
the native update at a fixed placement. We did not time physical-order
clipping with logical row order preserved, so these results leave
open the cost of matching the native update relative to that path.

\begin{figure*}[t]
\centering
\includegraphics[width=\textwidth]{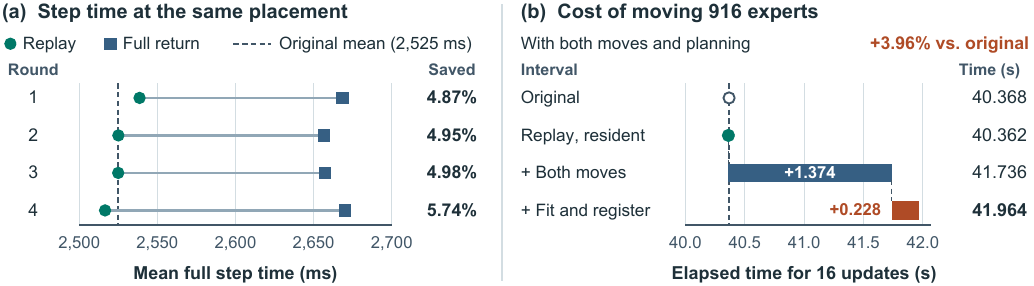}
\caption{DeepSeek-V2 Base on 64 A100s, four runs of the same 16 updates.
(a) Replay and full return use the same 458 cross-node swaps. Each
point averages per-step maxima over ranks. The dashed line is the
original layout's four-round mean. (b) The three replay times successively
include resident updates, both moves and planning. Here we take the
slowest rank over the entire interval. A different rank can be slowest
at each step in (a).}

\label{fig:ds64-cost}
\end{figure*}

\paragraph{DeepSeek-V2 on 64 A100s.}
For the first 458-pair placement in Section~\ref{sec:ds64}, we timed
the same 16 FineMath updates in four orders with profiling off. We
take the maximum time over ranks for each full optimizer step, including
the first step after migration. Full return and replay matched all 16
native losses and norms in every round. In the first round we also
compared all 104,496 weight and optimizer fields after returning the
experts at update~17. Both methods matched.

Each moved expert contributes 360 chunks. In the full-return
baseline, the original owner receives both gradient matrices into
reusable buffers solely to compute the norm. Both methods update
the expert on the GPU that ran it. Returning chunk sums cut clipping
traffic from 80.51\,GiB to 1.26\,MiB per update. Peak allocated
memory fell from 69.58 to 66.94\,GiB. Mean step time fell from
2,663.08 to 2,526.33\,ms, a 5.14\% saving over full return
(Figure~\ref{fig:ds64-cost}a). Replay won 63 of 64 paired steps.
The original layout averaged 2,525.03\,ms. Replay was faster than
the original in two rounds and slower in two.

Across rounds, the saving over full return ranged from 4.87\% to
5.74\% (Supplementary Table~S11). All four rounds repeat one window
with one microbatch per pipeline replica. The 64-GPU comparison uses
one full-return implementation. With more microbatches, pipeline
utilization can change while clipping still runs once per update.
The 5.14\% therefore applies to this schedule.

\paragraph{Qwen3 on 16 A100s.}
All four migrated runs use the same 2,159 layer--expert moves,
translated row addresses and local AdamW updates. Three return full
FP32 gradients. Fresh allocates buffers per update, Reuse retains
them and Stream stages at most 252\,MiB per rank. Replay sends
chunk sums. Native NCCL keeps the original placement.

Each held-out window used a different pair of nodes. We compare
methods within FineWeb-Edu (offset 2.5M) and within FineMath (12M).
Each block restored the same checkpoint, ran four warm-up updates,
then timed 64 updates with profiling off. We included both moves,
forward, backward, collectives, AdamW and the final BF16 gather.
We fitted the map before timing.

\begin{table}[t]
\centering\footnotesize
\setlength{\tabcolsep}{3.2pt}
\caption{Qwen3 mean ms per update over eight blocks and time saved
by replay against each row. Best selects the fastest full return
per cycle. Peak allocated memory (GiB) is the maximum across ranks
and blocks, equal to two decimals on both inputs.}
\label{tab:relay-core}
\begin{tabular}{@{}lrrrrr@{}}
\toprule
 & \multicolumn{2}{c}{FineWeb-Edu} & \multicolumn{2}{c}{FineMath} & \\
\cmidrule(lr){2-3}\cmidrule(lr){4-5}
Method & Time & Saved & Time & Saved & Peak \\
\midrule
Native NCCL & 1950.13 & 2.28\% & 2103.16 & 3.76\% & 55.37 \\
Fresh & 1931.95 & 1.37\% & 2055.14 & 1.52\% & 56.30 \\
Reuse & 1920.10 & 0.76\% & 2040.85 & 0.83\% & 60.56 \\
Stream & 1925.96 & 1.06\% & 2051.95 & 1.36\% & 55.61 \\
Best per cycle & --- & 0.68\% & --- & 0.76\% & --- \\
\midrule
\textbf{Replay} & \textbf{1905.52} & --- & \textbf{2023.98} & --- & 55.37 \\
\bottomrule
\end{tabular}
\end{table}

\paragraph{Choosing the fastest baseline each cycle.}
Each cycle ran all five methods in a rotating order and then in
reverse. We averaged the two block times per method, each taken
on its slowest rank, and used the geometric mean of paired ratios
over four cycles per window. All arms passed the numerical checks
(Supplementary Sections~A and~B).

Against native NCCL, replay saved 2.28\% and 3.76\%, including
the effect of placement (Table~\ref{tab:relay-core}). Reuse was
the fastest full return by four-cycle mean on both inputs. Replay
saved 0.76\% and 0.83\% against Reuse. Picking the fastest full
return anew each cycle narrowed those margins to 0.68\% and
0.76\%. Replay won all eight cycles by 0.05--1.36\%
(Supplementary Table~S5).

An earlier FineMath window (offset 2.5M) compared only Fresh and
Reuse against replay at this placement. Replay saved 1.14\% against
the faster of the two per cycle (0.38--1.73\% over four cycles).
Supplementary Tables~S3 and~S4 report that experiment separately.

\paragraph{Traffic and memory.}
Replay replaces 37.95\,GiB of clipping traffic per update with
607.2\,KiB, a $65{,}536\times$ reduction for full chunks. Ordinary
training collectives remain unchanged. Moving weights and state
costs 151.80\,GiB each way. Counting migration and clipping alone,
the payload over 64 updates falls from 2,732.48 to 303.65\,GiB.
Replay lowers peak allocated memory by 5.19\,GiB against Reuse,
0.93\,GiB against Fresh and 252\,MiB against Stream.

\paragraph{Can full return fit on one node?}
On eight A100s (EP8/EDP1), packed full return exhausted memory on
every rank at the first moved Qwen3 update. Stream (33 rounds per
update) and replay fit and matched all 64 native updates
(Supplementary Section~C).

\paragraph{Smaller models.}
On eight GPUs, replay reduced clipping traffic per update from
\OlmoeNormFullPayload{} to \OlmoeNormPartialPayload{} on OLMoE and
from \NormFullPayload{} to \NormPartialPayload{} on Granite.
Across eight matched block pairs, the median saving over full
return was \OlmoePartialFullDelta{}\,ms per update (1.57\%) on OLMoE.
On Granite replay cost a median \GranitePartialFullDelta{}\,ms more
(0.08\%) and won
four of eight pairs. All three Granite configurations had the same
sampled peak memory. At length 8,192 on Granite, replay passed the
64-update audit and cut clipping traffic from 2.17\,GiB to 34.69\,KiB
per update. Both methods peaked at 23.20\,GiB. Replay took 0.17\% longer.

\paragraph{Could full return hide the transfer?}
A runtime could start sending a gradient bucket as soon as its
last writer and reduction finish. The home rank could then overlap
the transfer with backward on earlier layers. Clipping still needs
the last bucket. The savings in this section depend on how much
communication remains exposed, and we did not time such an
overlapped implementation.

\subsection{When does a placement pay off?}
\label{sec:performance}

\begin{figure}[t]
\centering
\includegraphics[width=\linewidth]{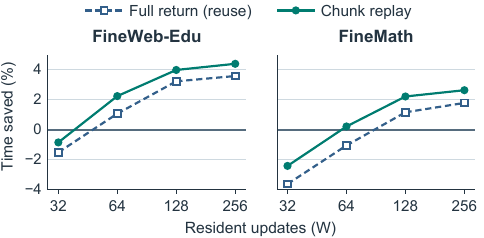}
\caption{Qwen3 time saved over native training as residency $W$
doubles from 32 to 256 updates. Each point uses the geometric mean
of two episode time ratios, including planning and both moves.
Positive values favor migration.}
\label{fig:residency}
\end{figure}

\begin{table*}[t]
\centering\footnotesize
\caption{Seconds saved over the original Qwen3 layout on 16 A100s.
Positive values favor migration. Left, complete episodes in both orders.
First and Last indicate when the original layout ran. Bold marks the
window and residency where only replay saved time. Right, replay savings
by phase at $W=64$, averaged over both orders. We use the rank with the
longest total time in each run. Totals use unrounded times.}
\label{tab:online-qwen}
\setlength{\tabcolsep}{3.0pt}
\begin{minipage}[t]{0.505\textwidth}
\centering
\begin{tabular*}{\linewidth}[t]{@{\extracolsep{\fill}}lr rrrr@{}}\toprule
& & \multicolumn{2}{c}{Full return} & \multicolumn{2}{c}{Replay} \\
\cmidrule(lr){3-4}\cmidrule(l){5-6}
Window & $W$ & First & Last & First & Last \\
\midrule
FineWeb-Edu & 32 & $-1.501$ & $-1.556$ & $-0.605$ & $-1.107$ \\
 & 64 & 1.115 & 2.501 & 3.480 & 4.080 \\
 & 128 & 9.606 & 9.990 & 11.804 & 12.400 \\
 & 256 & 20.030 & 20.742 & 25.360 & 24.683 \\
\midrule
FineMath & 32 & $-3.251$ & $-3.896$ & $-2.281$ & $-2.481$ \\
 & 64 & $-1.633$ & $-1.849$ & \textbf{0.565} & \textbf{0.159} \\
 & 128 & 3.815 & 3.160 & 6.975 & 6.310 \\
 & 256 & 9.667 & 10.432 & 14.367 & 15.260 \\
\bottomrule\end{tabular*}
\end{minipage}\hfill
\begin{minipage}[t]{0.458\textwidth}
\centering
\begin{tabular*}{\linewidth}[t]{@{\extracolsep{\fill}}lrr@{}}\toprule
& \multicolumn{2}{c}{Replay vs.\ original, $W=64$} \\
\cmidrule(lr){2-3}
Phase & FineWeb-Edu & FineMath\\
\midrule
Calibration & $+0.084$ & $-0.118$ \\
Write counts and fit & $-3.578$ & $-3.373$ \\
Register shards & $-0.808$ & $-0.738$ \\
Move in & $-0.500$ & $-0.496$ \\
Resident updates & $+8.713$ & $+5.216$ \\
Final sync and return & $-0.131$ & $-0.129$ \\
\midrule
Outside residency & $-4.933$ & $-4.854$ \\
Net saving & \textbf{+3.780} & \textbf{+0.362} \\
\bottomrule
\end{tabular*}
\end{minipage}
\end{table*}

\paragraph{Qwen3 with calibration and both moves.}
After four warm-up updates, we timed 16 calibration batches
and $W$ resident updates with profiling off. The slowest rank's
time includes route collection, fitting, registration, both moves
and final BF16 synchronization where applicable.

We fixed the maps fitted for $W=64$ (1,992 moves on FineWeb-Edu,
1,940 on FineMath). We ran native, replay and Reuse, then reversed
the order. All 48 episodes matched native losses and norms on every
rank, endpoint states and two untimed gradient probes
(Supplementary Section~B).

\paragraph{When did replay change the decision?}
Both methods lost time at $W=32$ and saved time on FineWeb-Edu
at $W=64$ (Figure~\ref{fig:residency} and Table~\ref{tab:online-qwen}).
On FineMath at $W=64$, full return lost 1.633 and 1.849 seconds.
Replay saved 0.565 and 0.159 seconds.

\paragraph{What determined the payoff?}
On FineMath, the 64 resident updates saved 5.216\,s. Other phases
cost an extra 4.854\,s, leaving 0.362\,s in a 165-second episode.
Writing counts, fitting the map and registering shards accounted
for 4.111\,s (84.7\%) of that extra time. Entry, final synchronization
and return added 0.625\,s together. Calibration, which includes
collecting the routing counts, added the remaining 0.118\,s.

On FineWeb-Edu the same
phases cost 4.386\,s, but resident updates saved 8.713\,s. The time saved during
training explains most of the gap between windows. Fitting includes
file I/O and process startup (Supplementary Section~B).

\par\medskip
\paragraph{Longer residencies.}
At 128 and 256 updates both methods saved time on both windows.
Replay beat Reuse in all 16 pairs. At 256 updates its geometric
mean savings were 4.41\% and 2.64\% over native training, and
0.85\% and 0.87\% over Reuse. Two run orders on nested input
prefixes give only a bracket for break-even on each window.

\paragraph{DeepSeek-V2 across nodes.}
On the 458-pair layout, 16 resident updates took 40.362\,s against
40.368\,s on the original layout (Figure~\ref{fig:ds64-cost}b).
Moving 281.78\,GiB each way brought the elapsed time to 41.736\,s.
Adding 0.228\,s for fitting and registration gives 41.964\,s, or
3.96\% longer than the original. Initial route collection shared
the warm-up step. We did not time it separately.

The slowest rank over the whole interval can differ from the
slowest rank on a given step. Averaging per-step maxima puts
replay $1.30$\,ms behind the original. Both measurements put the
resident difference well below the cost of transferring state.
These timings cannot distinguish changes in expert computation,
dispatch or pipeline stalls. Supplementary Section~F reports a
separate diagnostic with smaller within-node swaps.

\paragraph{Limits on placement.}
The 64-GPU router limits each token to three logical groups. Imposing
a separate limit of three physical GPUs in an offline eight-rank
study forced all groups to stay intact on the recorded inputs. No
feasible permutation reduced the peak row count (Supplementary
Section~D). Section~C of the supplement reports load and adaptation
experiments on smaller models.

\paragraph{Scope.}
Our moves are one-to-one permutations. Replicating an expert could
split its GEMM and introduce a new gradient sum before clipping.
Replay alone would not preserve that sum.

Our longest residency was 256 updates. On Granite, restoring
a migrated checkpoint at home
reproduced 16 uninterrupted updates. Two allocations produced different
native trajectories, and replay matched each allocation's own run.
Two builds also produced different gradient and optimizer digests
at matching losses and norms (Supplementary Sections~A and~C).
The reference is specific to the allocation, kernels and bucket layout.
We did not measure convergence or final model quality.

\section{Conclusion}
\label{sec:conclusion}

A change in the grouping of identical gradients can alter the next
batch's expert assignments through one clipping multiplier. The
reciprocal experiment on DeepSeek-V2 isolated that change. On Qwen3,
we could remove its effects for 128 updates even though the two
loss curves had stayed close.

When the gradients agree, returning chunk sums lets a migrated run
follow the original kernel's reduction at a fraction of the traffic
of full return. This changed which method broke even on one Qwen3
window. On DeepSeek-V2 the relocated experts took about as long to
train as before, leaving no time savings to pay for moving them.

\paragraph{Reproducibility.}
The supplement documents numerical controls, timings, memory
and placement constraints. The source package contains the paper,
figures and supplement. It excludes checkpoints, code and raw logs.

\clearpage
\begingroup
\urlstyle{rm}
\def\UrlBreaks{\do\/\do\.\do\-\do\_\do\#\do\?\do\&\do\=}
\def\UrlBigBreaks{\do\/}
\Urlmuskip=0mu plus 0.2mu\relax
\raggedright
\bibliography{references}
\bibliographystyle{mlsys2025}
\endgroup

\section*{AI Usage Disclosure}
We used OpenAI Codex and Gemini to assist with implementation, experiment
execution, manuscript editing and figure and table preparation. Codex
also assisted with literature searches, proposing experimental controls,
checking numerical and timing summaries against archived records, and
revising the exposition. The training inputs came from the cited corpora.
The authors take responsibility for the experimental design, analysis
and conclusions.

\end{document}

\onecolumn
\raggedbottom
\mlsystitle{\preprinttitle\texorpdfstring{\\}{ -- }Supplementary Material}
\preprintbyline
\preprintcorrespondence
\appendix
\renewcommand{\thetable}{S\arabic{table}}
\renewcommand{\thefigure}{S\arabic{figure}}
\section{Numerical checks at a placement change}

\paragraph{Matched clipping forks.}
For each row of Table~\ref{tab:forks} we restored the native pre-update
state and batch. Native execution, physical-order clipping and chunk replay
agreed on 30,000 gradient fields before clipping. At update~14, the 40,974
differing fields comprise 1,098 BF16 weights, 13,168 FP32 masters and
13,354 fields in each of two AdamW moments.
Chunk replay matched the native post-update state in all four forks.

\begin{table}[ht]
\centering\small
\caption{All four clipping-active updates on the original 64-update Qwen3 window. Norms and scales are hexadecimal
IEEE 754 binary32 bit patterns. The last column counts logical fields that differ
from the reference in at least one element after physical-order clipping.}
\label{tab:forks}
\begin{tabular}{@{}rrrrrr@{}}\toprule
Update & Native norm & Physical norm & Native scale & Physical scale & Changed fields \\
\midrule
7 & \texttt{3f84179e} & \texttt{3f84179e} & \texttt{3f78119e} & \texttt{3f78119e} & 0 \\
14 & \texttt{3f8072e1} & \texttt{3f8072e0} & \texttt{3f7f1afc} & \texttt{3f7f1afe} & 40,974 \\
24 & \texttt{3f83b76c} & \texttt{3f83b76c} & \texttt{3f78c6ca} & \texttt{3f78c6ca} & 0 \\
36 & \texttt{3fabcb7f} & \texttt{3fabcb7f} & \texttt{3f3ebd2b} & \texttt{3f3ebd2b} & 0 \\
\bottomrule\end{tabular}
\end{table}

\paragraph{Exposure to clipping on two further inputs.}
On FineWeb-Edu at token offset 2.5 million and FineMath at offset
12 million, the native norm exceeded 1.0 on seven of 64 updates per
window. Within updates 17--48, the part of the numerical audit scheduled
for the relocated placement, the counts were two and five, respectively.
A native repeat reproduced every per-rank loss and norm. An active clip alone does not tell us whether
moving experts would change the multiplier.
We also tested full return with fresh, reusable and bounded streaming
buffers, and chunk replay. All six runs per window matched on every
rank's loss and norm at all 64 updates, on two probes of 30,000 gradient
fields each and on five checkpoints of 70,290 state fields each.

\paragraph{Why a tensor total can be insufficient.}
For the two-slot example in Section~4, take 110 single-element tensors.
The first holds 2 and the rest hold zero. These tensors fill one
Transformer Engine launch, leaving slot zero equal to 4. A final tensor
has two chunks of 65,536 elements. Put one nonzero $2^{-11}$ in its
first chunk and two in its second chunk. For the other input, exchange
the chunks. The two tensor totals agree even in exact arithmetic.
FP32 spacing at 4 is $2h$, where $h=2^{-22}$. With ties rounded to even,
adding $h$ to slot zero leaves 4. Cleanup adds $2h$ from slot one,
giving $4+2h$. Exchanging the chunks puts $4+2h$ in slot zero before
cleanup adds $h$, which rounds the result to $4+4h$. The square roots
round to 2 and $2+h$. Let every other rank contribute zero. Clipping at
one with $\epsilon=10^{-6}$ gives FP32 multipliers \texttt{3efffff8} and
\texttt{3efffff6}. On an A100, Transformer Engine 2.20.2 returned
\texttt{3a5db3d7} for the final tensor's norm on both inputs and
\texttt{40000000} and \texttt{40000001} for the full lists.

\paragraph{Two different changes to the reduction.}
With the same FP32 partials and native scratch-slot assignments, we
reversed the order of launches within a slot. At Qwen3 updates 7, 14,
24 and 36, the reversal changed 4,294, 4,341, 4,296 and 4,256 scratch
values, respectively. Each case had 5,120 eligible slots with at least
three nonzero contributions. The final clipping multipliers and the
70,290 logical fields still matched at each update. Table~\ref{tab:forks}
instead groups the gradients by their new physical owners.

In the single-node DeepSeek-V2 Base experiment we checked all 235,741,434,880 BF16 gradient
elements against the GPU manifest at each of two updates. On the
first batch, at the original placement, taking the norm from the exact
sum of squares and rounding once gave \texttt{407d4cda}. The training
kernel gave \texttt{407d4cdb}. The respective clipping multipliers were
\texttt{3e815d40} and \texttt{3e815d3f}. On the second batch at the
original placement, the training norm (\texttt{40604ec0}) was again
one ULP above the single-round result. After ordinary migration, both
reductions gave the same norm and multiplier (\texttt{4061384d},
\texttt{3e917e49}).

\paragraph{Live training checks.}
For Qwen3 and DeepSeek-V2-Lite, migration occurs before update 17 and
return before update 49. All ranks match the native loss and clipping
norm throughout the 64 updates. At updates 16, 17, 48, 49 and 64, the
audit checks the BF16 model, FP32 master weights and AdamW state.
It compares 70,290 fields per checkpoint on Qwen3 and 23,542 on
V2-Lite. Each of two full-gradient probes covers 30,000 and 11,008
fields, respectively. The probe hashes each parameter's complete
\texttt{main\_grad} buffer after DDP finishes gradient reduction and
before clipping. We match expert buffers by logical expert and replica
and dense buffers by parameter and rank. On V2-Lite, physical-order
clipping agreed on all three clipping-active forks.

For Granite EP2/EDP4, each four-rank reduction used two ranks per node.
We warmed the model on the first 20 FineMath batches and restored that
state before each arm. Across 24 layers we exchanged one same-slot pair
per layer after update 8 and returned it after update 24. All four arms
matched the two probes (890 gradient tensors per rank), all 32 per-rank
losses and norms, and nine checkpoints of 1,760 optimizer parameter
shards. After the final BF16 gather, the raw model, FP32 masters,
moments and optimizer metadata matched. We repeated this numerical audit
on different physical GPUs on the same two hosts. The two allocations
used identical weights, token IDs and warm-up batches. NCCL logged four
ring channels for the initial eight-rank communicator on one allocation
and six on the other, with different rank orders. All eight native
gradient hashes on the first post-warm-up probe differed across
allocations. Each moved run still matched its own native reference.

On each allocation we forked updates 9--24 three ways from their native
pre-update states. All 890 pre-clipping gradients per rank matched on
every fork. On the first allocation the physical-order norm shifted by
one ULP at updates 9, 10, 13 and 15. Only updates 13 and 15 changed the
applied multiplier, altering 92 and 108 BF16 weight fields, respectively.
On the second allocation the norm shifted at updates 16 and 17. Only
update 16 changed the multiplier (\texttt{3e320646} to
\texttt{3e320645}), altering 48 BF16 weight fields. Each changed update
also altered 1,712 FP32 master shards and all 1,760 shards of each AdamW
moment. Counts include each rank's local fields. Chunk replay matched all
12,424 post-update fields in every fork and recovered each allocation's
independent native checkpoint at update 32.

\paragraph{Keeping AdamW on its original GPU.}
On the first Granite allocation we left the FP32 master weights, both
moments and step counters on their home ranks. After the usual EDP
ReduceScatter, each execution rank sent its reduced FP32 gradient shard
home. The home rank used stock clipping and AdamW. Updated BF16 shards
went back to the execution ranks before the existing parameter gather.
The first forward on the moved layout received its weights at entry.
After the last resident update the weights were already home.

From the same warm state, both policies matched the native loss, norm and
applied clipping factor on all eight ranks for 32 updates. At each of the
16 resident updates the audit also matched 7,120 pre-clipping gradient
fields and 12,424 model and optimizer fields across ranks. For the
48 moved experts the fixed optimizer sent 288\,MiB of FP32 shards and
144\,MiB of BF16 shards per resident update. Moving the optimizer required
two transfers of four BF16 replicas and three sharded FP32 fields per
parameter, totaling 2.8125\,GiB, plus 4.5\,KiB of chunk partials per
resident update. With this layout and both switches charged, the payloads
cross at the seventh resident update. We count application bytes sent
between EP ranks, excluding ordinary training traffic and copies made to
verify tensors. We did not time the fixed optimizer.

\paragraph{Switch checks.}
Before copying state the installer checks the local slot, shard interval,
bucket scale and offset, field type, optimizer group, step counter and
hyperparameters. Section~4.1 describes the row-order and bucket tests.

\paragraph{Reference implementation.}
The bitwise reference starts from converted weights in the same
Megatron runtime. We also checked the forward conversion separately.
On 1,024 Granite tokens, BF16 logits had a relative $L_2$ difference
of 1.69\% from Transformers and agreed on 97.36\% of top-one
predictions. On 64 V2-Lite tokens the corresponding logit difference
was 1.82\%, with 98.73\% agreement on top-six expert selections.

\paragraph{Single-node DeepSeek-V2 Base backward and optimizer controls.}
We assigned decoder layer $i$ (zero-based) to GPU
$\lfloor 8i/60\rfloor$. In each GPU's first seven routed layers, we moved
experts $0,20,\ldots,140$ to the next GPU in a ring. The resulting
$8\times7\times8=448$ experts carried 147,975,045,120 bytes of BF16
weights, FP32 masters and nonzero moments. Batch two starts at FineMath
token offset 2,504,096. We used deterministic attention backward and
activation recomputation. AdamW used a learning rate of $10^{-5}$,
$(\beta_1,\beta_2)=(0.9,0.95)$, $\epsilon=10^{-8}$, weight decay 0.1
and a clipping threshold of 1.0.

In block~59 all 160 routed experts matched on
their forward inputs, outputs and corresponding gradients. Of the 15
binary addition trees on the four branches, one reproduced each layout
at every coordinate. At token~0, channel~2, the final BF16 word was
\texttt{0xb648} in the original order and \texttt{0xb647} in the
migrated order. Two entries of the preceding RMSNorm weight gradient
changed sign. In the next block visited by backward (block~58), every
one of the 493 parameter gradients contained a difference. Across that
block, 2,303,572,637 of 3,972,116,480 BF16 elements differed (57.99\%).

We summed squared norms and inner products exactly over the two saved
BF16 parameter-gradient vectors. The $L_2$ norm of their difference,
relative to the original gradient in the same group, was 0.0575\% for
all parameters in block~59, 0.376\% for its post-attention RMSNorm
weight, and 0.333\% across block~58. Over the whole model, 1,051,068,250
entries (0.446\%) switched between positive and negative values.
For native gradient $g$ and migrated gradient $h$, the scalar minimizing
$\lVert g-ah\rVert_2$ is $a=(g^\top h)/(h^\top h)=0.995883$.
We used the exact dot products to compute the 1.153\% relative residual.

We repeated update two for the RMSNorm on its assigned A100, starting
each time from the same FP32 master and both nonzero moments. Pairing the
native gradient with its recorded multiplier reproduced every field in
the native training journal, as did the migrated pair for its journal.
The crossed pairs separate the two changes (Table~\ref{tab:rms-adam}).

\begin{table}[ht]
\centering\small
\caption{DeepSeek-V2 Base, block 59 post-attention RMSNorm. Each cell
counts elements that differ from the native update among 5,120.
Rows use the recorded gradient and global clipping multiplier from the
indicated layouts.}
\label{tab:rms-adam}
\begin{tabular}{@{}llrrrr@{}}\toprule
Gradient & Multiplier & BF16 weight & FP32 master & First moment & Second moment \\
\midrule
Native & Native & 0 & 0 & 0 & 0 \\
Migrated & Native & 0 & 432 & 2,733 & 2,733 \\
Native & Migrated & 0 & 347 & 5,120 & 5,114 \\
Migrated & Migrated & 0 & 587 & 5,120 & 5,120 \\
\bottomrule\end{tabular}
\end{table}

We read the saved second-update FP32 masters and moments for all
1,344 matrices of the 448 moved experts. Rounding the masters to BF16
reproduced each weight hash in both GPU journals. From the common
first-update checkpoint, native AdamW changed 2,223,882,640 BF16
entries (21.04\%). The two second-update outputs differed in 0.356\%
of entries. Their $L_2$ distance was 0.00571\% of the native weight
norm, or 8.48\% of the native update norm on these matrices.
Measured separately over each expert's three matrices, the median
ratio was 8.51\% and the middle half ranged from 7.20\% to 9.88\%.
At FP32, 96.39\% of master coordinates and over 99.95\% of coordinates
in each moment differed.

For the FP32 counterfactual, we used the four recorded BF16 arrays
before the join. We promoted each operand, applied the two addition
orders in FP32, then rounded each sum to BF16. CPU and A100 replays
agreed word for word on all 20,971,520 outputs for both orders.
We recorded full-array digests and sampled operands and results at
every 257th coordinate, starting at zero.

The original AdamW run completed all 29,102 tensors in one process.
The migrated run reached 29,059 before timeout and used the same CUDA
code to finish the remaining 43 from saved gradients, state and multiplier.
For the repaired run, the backward pass used the original addition tree
at each moved layer. Its four incoming branch hashes and outgoing sum
matched the original in all 59 routed layers. In this instrumented pass,
the natural sum already matched in layer~16 and all three unmoved layers.
We then replayed the second AdamW update per tensor on its assigned
GPU, using the recorded global multiplier and the three FP32 state
planes from update one. We compared all 29,102 records with both the
original and untreated runs, including every step counter.
Once the multiplier is known, these AdamW updates are independent. The
replay supplies numerical comparisons only.
This implementation reduces a list of per-parameter norms. Returning
one FP32 value for each moved matrix ($1{,}344\times4=5{,}376$ bytes)
restored the original lists. For the untreated gradients on batch two,
both ownership groupings and a single-round calculation from the exact
sum of squares gave the same multiplier. This agreement is specific to
that input. On batch one, rounding only once changed the multiplier by
one FP32 ULP.

Section~\ref{sec:repeat236} compares two untreated migrations on
different allocations and reports the separate backward timings.

\paragraph{DeepSeek-V2-Lite boundary checks.}
In Megatron we moved 678 layer--expert pairs at EP8/EDP2. We used
Transformer Engine 2.20.2 grouped GEMMs and FP32 routing, with CUDA
graphs and shared-expert overlap off. Two native runs and one migrated
run agreed at $16\times26\times2=832$ rank--layer--batch boundaries
per run. We checked MoE inputs, outputs, output gradients, branch
operands, input gradients, hook order and RMSNorm weight gradients.
Both gradient probes (11,008 fields each) and four AdamW updates
(23,542 state fields each) agreed. We saw no differing sum to repair.

\section{Recomputing the Qwen3 full-update measurements}

Qwen3-30B-A3B-Base used EP8 within each eight-A100 node and EDP2
across nodes. Tables~S3 and~S4 use FineMath at offset 2.5M, one
4,096-token sequence per rank per update.
All arms restored the same state and inputs for two 64-update blocks
per mirrored cycle. With profiling off, each block included forward,
backward, collectives, AdamW, the last BF16 gather and both moves where
applicable. Layout fitting preceded timing.

\begin{table}[ht]
\centering\small
\caption{Qwen3 on FineMath. Times are cycle means in milliseconds per
complete update. The last three columns report the percentage of time
saved by replay against each indicated baseline. Full allocates fresh
buffers per update. Reuse keeps them live. Best selects the smaller of
Full and Reuse within that cycle.}
\label{tab:cycles}
\begin{tabular}{@{}rrrrrrrr@{}}\toprule
 & \multicolumn{4}{c}{Time per update (ms)} &
 \multicolumn{3}{c}{Time saved (\%)} \\
\cmidrule(lr){2-5}\cmidrule(l){6-8}
Cycle & Native NCCL & Full & Reuse & Chunk replay & Native & Reuse & Best \\
\midrule
1 & 1,887.09 & 1,856.88 & 1,868.42 & 1,824.79 & 3.30 & 2.34 & 1.73 \\
2 & 1,921.33 & 1,862.14 & 1,857.62 & 1,827.54 & 4.88 & 1.62 & 1.62 \\
3 & 1,909.81 & 1,854.01 & 1,852.24 & 1,836.72 & 3.83 & 0.84 & 0.84 \\
4 & 1,906.47 & 1,864.99 & 1,849.86 & 1,842.81 & 3.34 & 0.38 & 0.38 \\
\midrule
\multicolumn{5}{l}{Time saved from geometric mean of paired ratios (\%)} &
3.84 & 1.30 & 1.14 \\
\bottomrule\end{tabular}
\end{table}

\paragraph{Pairing.}
Taking the slowest rank in each block, let $t_{a,c}$ be the mean of both
blocks of arm $a$ in cycle $c$. The percentage reduction against $b$ is
\[
100\left[1-\exp\left(\tfrac{1}{4}
  \sum_{c=1}^{4}\log(t_{\mathrm{chunk},c}/t_{b,c})\right)\right].
\]
For the Best column, $t_{b,c}=\min(t_{\mathrm{Full},c},t_{\mathrm{Reuse},c})$.
We use unrounded times. The three relocated methods share one prefitted placement and
translated row addresses. Native NCCL keeps the original placement.
All 32 terminal losses and norms matched, as did model and optimizer
fields at each arm's first timed endpoint. Chunk replay beat reuse in
every cycle by 0.38--2.34\% and in both halves of all four cycles.
The reductions were 1.39\% in forward order and 1.21\% in reverse
order. Replay saved 1.43\% against fresh buffers. Median block times
were 1,909.81, 1,862.02, 1,858.32 and 1,829.18\,ms per step in column order.

\paragraph{Memory measurements.}
In the synchronized optimizer sample (Table~\ref{tab:memory}), reuse
already held the receive buffers when the step began. Reserved memory
peaked at 60.67\,GiB in all four arms.

\begin{table}[ht]
\centering\small
\caption{Qwen3 allocated memory. Start is the largest rank's allocation
immediately before its second optimizer sample. Increase is the largest
rank-local rise during that sample. The last column includes the entire
training block and its boundaries.}
\label{tab:memory}
\begin{tabular}{@{}lrrr@{}}\toprule
Arm & Start (GiB) & Increase (MiB) & Block peak (GiB) \\
\midrule
Native NCCL & 51.11 & 0.003 & 55.37 \\
Full return & 51.11 & 5,316.001 & 56.30 \\
Full return, reuse & 56.30 & 0.003 & 60.56 \\
Chunk replay & 51.11 & 2.190 & 55.37 \\
\bottomrule\end{tabular}
\end{table}

\paragraph{Time before a new map can be used.}
In the 24 Qwen3 blocks with a prefitted relocated map, the recorded
entry and return exchanges together took 272.4--273.6\,ms on each
block's slowest rank. These internal timers start after parameter
synchronization and the initial barrier. The complete block timer
also includes those waits.
Eight earlier Qwen3 episodes recorded a synchronized timestamp on each
rank after 16 calibration updates, after writing and fitting, and after
registering optimizer shards, all before migration. At each boundary we
take the maximum cumulative time across 16 ranks, then subtract the
paired native time. The four-pair means were 0.04, 3.81 and 5.48 seconds,
respectively. The final differences were 4.38, 5.73, 6.52 and 5.29 seconds.
All four fits reproduced the original route digest and placement. These
episodes used the earlier row-remapping implementation. A separate
experiment below times planning and execution together.

\paragraph{Fixed placement on two held-out inputs.}
We kept the same 2,159 moves as in Table~\ref{tab:cycles} and added a
third full-return baseline. Stream uses 252\,MiB of staging space per
rank. The two inputs start at token offsets 2.5M in FineWeb-Edu and
12M in FineMath. After four warm-up updates from each offset we timed 64 complete
updates with the same endpoints as in Table~\ref{tab:cycles}. Each
cycle rotates the order of the five methods and repeats it in reverse
(Table~\ref{tab:heldout}). We used different A100 allocations for the
two inputs and compare only within a cycle. Reuse had the lowest
four-cycle mean among full-return methods on both windows. Replay saved
0.76\% and 0.83\% relative to that fixed choice, respectively.
For each input, a separate 64-update audit compared two native runs and
four migrated runs. All matched on the two gradient probes, five checkpoints
and per-rank losses and norms described in Section~A.

\begin{table}[ht]
\centering\small
\caption{Held-out Qwen3 windows. Each time averages two block means in
milliseconds per complete update. Saving compares replay with the
fastest of Fresh, Reuse and Stream in that cycle.}
\label{tab:heldout}
\begin{tabular}{@{}lrrrrrrr@{}}\toprule
Window & Cycle & Native & Fresh & Reuse & Stream & Replay & Saving (\%) \\
\midrule
FineWeb-Edu & 1 & 1937.13 & 1944.28 & 1917.38 & 1916.95 & 1911.24 & 0.30 \\
 & 2 & 1944.35 & 1925.60 & 1929.49 & 1923.60 & 1897.50 & 1.36 \\
 & 3 & 1978.57 & 1933.46 & 1915.80 & 1936.52 & 1911.37 & 0.23 \\
 & 4 & 1940.46 & 1924.46 & 1917.75 & 1926.75 & 1901.98 & 0.82 \\
\midrule
FineMath & 1 & 2092.04 & 2063.90 & 2034.24 & 2037.34 & 2033.23 & 0.05 \\
 & 2 & 2111.92 & 2044.78 & 2050.58 & 2059.42 & 2018.14 & 1.30 \\
 & 3 & 2106.51 & 2046.93 & 2045.23 & 2047.49 & 2025.60 & 0.96 \\
 & 4 & 2102.17 & 2064.94 & 2033.36 & 2063.55 & 2018.95 & 0.71 \\
\bottomrule\end{tabular}
\end{table}

\paragraph{Online episodes.}
Here the first resident batch starts exactly at the indicated offset.
We used four untimed warm-up batches and 16 timed calibration batches
immediately before it. Both inputs ran on the same two nodes. Each
migration arm gathered and serialized expert counts and fitted its
own map, holding the planning horizon at 64. The maps were identical
between return methods and across $W$ within each input. We timed
registration, migration, $W$ resident updates, final BF16 synchronization
and return in addition to calibration and fitting. Native training used
the same inputs and final synchronization. Profiling was off throughout.

\begin{table}[ht]
\centering\small
\caption{All 48 Qwen3 episode times in seconds, in execution order.
Within each half, subtract Replay or Reuse from Native to obtain the
savings in Table~5 of the main paper. We use unrounded times.}
\label{tab:episodes}
\begin{tabular}{@{}lr rrr rrr@{}}\toprule
 & & \multicolumn{3}{c}{Native first} & \multicolumn{3}{c}{Native last}\\
\cmidrule(lr){3-5}\cmidrule(l){6-8}
Window & $W$ & Native & Replay & Reuse & Reuse & Replay & Native\\
\midrule
FineWeb-Edu & 32  & 100.962 & 101.567 & 102.463 & 102.531 & 102.082 & 100.975\\
 & 64  & 167.791 & 164.311 & 166.676 & 165.749 & 164.171 & 168.251\\
 & 128 & 302.427 & 290.623 & 292.821 & 293.118 & 290.708 & 303.108\\
 & 256 & 567.091 & 541.731 & 547.061 & 547.235 & 543.294 & 567.977\\
\midrule
FineMath & 32  & 98.501 & 100.782 & 101.752 & 102.351 & 100.937 & 98.456\\
 & 64  & 165.801 & 165.237 & 167.434 & 167.186 & 165.178 & 165.338\\
 & 128 & 298.792 & 291.817 & 294.976 & 295.451 & 292.301 & 298.611\\
 & 256 & 560.068 & 545.701 & 550.400 & 550.245 & 545.416 & 560.676\\
\bottomrule\end{tabular}
\end{table}

For each run in Table~\ref{tab:episodes}, we checked 70,290 state
fields after warm-up and at the end of the episode. We compared the per-rank
loss and norm at all $16+W$ updates. Outside the timer we restored the
tested placement and ran two backward passes without updating weights,
comparing 30,000 gradient fields per pass. The four values of $W$ use
nested prefixes, so they describe how costs accumulate on each input.

For phase comparisons we used the rank with the longest \emph{total}
time in each episode. At $W=64$, resident updates saved replay 8.713\,s
on FineWeb-Edu and 5.216\,s on FineMath, averaged over both orders
against native. All other phases together added 4.933 and 4.854\,s.
Table~5 reports the individual differences. Calibration includes count
collection. Rank zero writes the counts and launches the fit in a
separate process while the other ranks wait. The entry and return
timers include synchronization. The 272.4--273.6\,ms exchange times
and 5.48\,s preparation cost above come from separate experiments.

\section{Capacity, input windows and checkpoint restart}

\paragraph{Online adaptation on Granite.}
At length 4,096 the gate rejected all eight moves on three windows
with two unannounced corpus switches. It saved 2.00--4.62\% over greedy
placement but trailed native by 0.16--2.02\%. At length 8,192 the
gate accepted three moves (Table~\ref{tab:online-main}).

\begin{table}[ht]
\centering\small
\caption{Granite at length 8,192 on eight A100s. Seconds per episode
averaged over two mirrored runs, including observation updates and final
BF16 synchronization. Fixed uses a separate FineMath shard for fitting.}
\label{tab:online-main}
\begin{tabular}{@{}lrrrrr@{}}\toprule
Window & Updates & Native & Fixed & Greedy & Gated \\
\midrule
FineMath & 96 & 60.195 & \textbf{53.989} & 57.056 & 60.783 \\
Corpus switch & 80 & 49.302 & \textbf{45.402} & 48.068 & 47.811 \\
FineWeb-Edu & 70 & 42.753 & \textbf{40.772} & 41.521 & 41.012 \\
\bottomrule\end{tabular}
\end{table}

\paragraph{Qwen3 memory limit.}
On two separate eight-A100 hosts (EP8/EDP1, length 4,096), packed
return passed both probes and 16 native updates. All ranks ran out
of memory at migration. Rank~6 requested 3.90\,GiB with 1.13\,GiB free.
On the second host, streaming (252\,MiB per rank, 33 rounds) and replay
matched 64 per-rank losses and norms, 15,000 fields per gradient probe
and 53,346 fields at each of five checkpoints. On recorded shards,
doubling the buffer would require 17 rounds on one node and 11 per EP
group on two nodes, down from 22 and 21 on the two groups.

\paragraph{Earlier controls.}
In an earlier 16-GPU FineMath test, only streaming and replay shared
an uncontended mirrored cycle. Replay took 1,844.76 versus
1,895.52\,ms per update (2.68\% less). Both passed the 64-update audit.
We excluded this cycle from Table~\ref{tab:heldout}. On eight GPUs,
Granite at length 8,192 took 0.17\% longer with replay than full
return over four cycles ($-0.85\%$ to $+0.92\%$).

\paragraph{Timer endpoints.}
Eight earlier episodes each for Qwen3 and V2-Lite included 16 calibration
and 64 resident updates. All matched native losses, norms and final
optimizer state. Writing and fitting added 3.77 and 0.92 seconds.
Online placement took 4.09\% and 2.57\% longer than native, respectively.
Native timers then excluded the final BF16 gather. We corrected that
asymmetry in Table~\ref{tab:episodes}.

\paragraph{Row order.}
With expert locations fixed, gathering rows added 75.46\,ms per Qwen3
update and 30.28\,ms on V2-Lite, exceeding the respective placement savings
of 75.17 and 25.72\,ms. On another Granite FineMath shard, a fixed
eight-update placement beat tuned SM in four of eight pairs.

\begin{figure}[ht]
\centering
\includegraphics[width=0.78\linewidth]{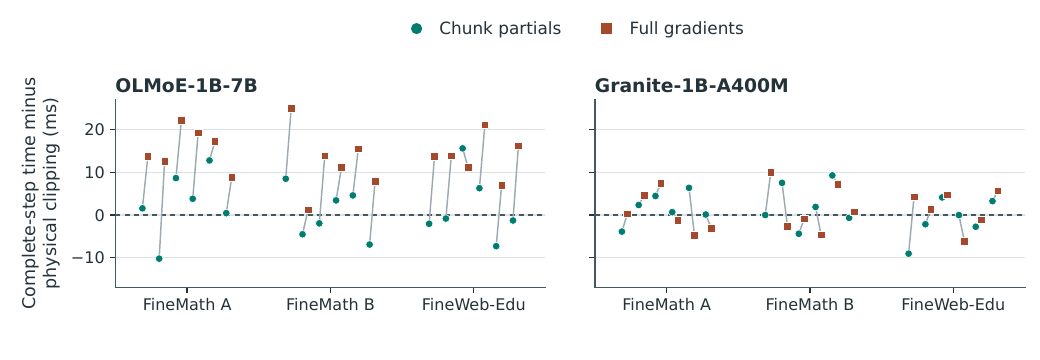}
\caption{Full-update cost relative to physical-order clipping, averaged
over both run orders. We reset the state before each fork. Each model
contributes six pre-update states per window.}
\label{fig:matched-forks}
\end{figure}

\paragraph{Slot restriction.}
On Granite, Qwen3 and V2-Lite at EP8, respectively, 25\%, 6.25\% and
12.5\% of inter-rank pairs share a slot. All 2,688, 21,504 and 5,824
such pairs passed geometry checks. We tested arithmetic on the
placements actually run.
We tried one swap per Qwen3 layer on native updates 15--30. Among
448 same-slot or 7,168 unrestricted pairs, we minimized summed peak
rows over both replicas, breaking ties by expert ID. The unrestricted
fit crossed slots in 42 of 48 layers. On the next 64 updates the two
maps saved 4.99\% and 5.27\% in peak rows, and 4.95\% and 5.22\% in
peak remote endpoint rows. These are counts from recorded routes.

\paragraph{One map on three inputs.}
We applied the same 2,159 moves to 16 native updates on FineMath
(offsets 2.5M and 12M) and FineWeb-Edu (2.5M). Of 1,536
update--layer--group observations per input, peak rows fell in
1,439, 1,463 and 1,105 cases, respectively. Summed peaks fell
14.41\%, 15.06\% and 6.91\%. Off-rank shares changed by at most
0.032 percentage points.

\paragraph{Cross-domain fit.}
Across 1,280 Granite calibration updates on FineMath and Python,
a mixed-data fit gave the best fixed map. Choosing the fastest block
per domain in hindsight saved a further 0.65\% (0.27\% and 1.30\%
by order), or 0.48\% excluding registration and both moves.

\paragraph{Restart.}
Granite moved 740 expert projections after update~20 and saved after
update~28. Restoring either layout at home matched uninterrupted training
on two 2,512-field probes, 16 losses, norms and learning rates, the
token cursor, per-rank RNG and 7,552 state fields at updates 28, 29, 36
and 44. Each 19.06\,GiB checkpoint took 39.07\,s to save. Loading took
3.68\,s for native and 5.53\,s for resident, including integrity checks
and synchronization (one observation each).

\paragraph{Workspace.}
Reusing the OLMoE transport workspace removed two 672\,MiB allocations.
Median installation time on the slowest rank fell from 83.61 to
68.99\,ms. This excludes training.

\begin{figure}[ht]
\centering
\includegraphics[width=\textwidth]{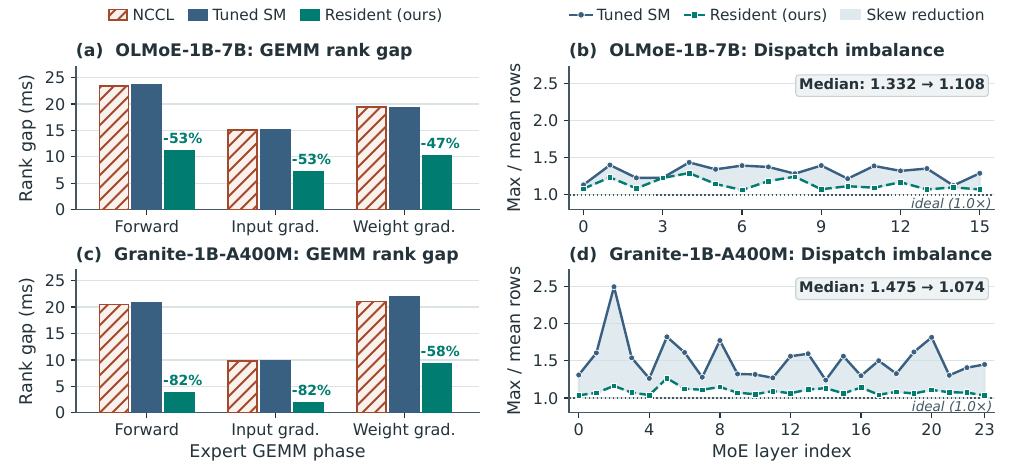}
\vspace{-6pt}
\caption{One matched FineMath update on eight A100s. OLMoE has 16
layers (top) and Granite has 24 (bottom). Left, we sum the
per-layer gap between the slowest and mean rank for one expert GEMM
phase. Device intervals can overlap across streams. Right, the ratio
of peak to mean dispatch rows falls as the placement spreads busy
experts across ranks. The dotted line marks perfect balance.}
\label{fig:trace}
\end{figure}

\paragraph{Load on the busiest GPU.}
On a separate FineMath prefix we tried five SM transports and
two NCCL ReduceScatter schedules on one node. Tuned SM (streaming multiprocessor transport) and Resident
use the fastest numerically exact pair. NCCL and Tuned SM show
similar rank gaps (Figure~\ref{fig:trace}).
Migration lowered the median peak-to-mean dispatch row ratio from
\FineMathSkewBefore{} to \FineMathSkewAfter{} on OLMoE and from
\GraniteSkewBefore{} to \GraniteSkewAfter{} on Granite. Expert forward
rank gaps fell by 53.1\% and 81.7\%. Logical EP payloads and dense
ReduceScatter signatures matched. Physical off-rank bytes rose
slightly while per-layer peak remote receive volumes fell.

On two-node V2-Lite the ratio fell from 1.182 to 1.066. Restoring row
order with a gather cost the time saved. Qwen3 translates addresses
instead.

\paragraph{Should the planner adapt to every input?}
On eight A100s we compared a prefitted map with greedy and gated
placement on Granite at length 8,192. Both online policies first
considered a move after 32 updates. The gate moved twice during a
switch from FineMath to FineWeb-Edu and once on FineWeb-Edu alone,
saving 3.02\% and 4.07\% over native. The fixed map was fastest
on all three windows, saving 4.63--10.31\%. All 1,968 timed updates
matched native losses and norms, and every episode matched the final
optimizer state.

\section{What can move under a device-limited router?}
\label{sec:full-deepseek}
This offline experiment imposes a cap on physical destinations.
In the distributed experiment in Section~F each EP group instead
has 16 ranks and the router limits only logical groups. In each of 59 routed layers,
\href{https://arxiv.org/abs/2405.04434}{DeepSeek-V2 Base} selects six
of 160 experts from at most three of eight groups. Can we redistribute
load while keeping every token on at most three GPUs? We kept the six
choices, one copy per expert and 20 experts per GPU. Each layer used
one map across six disjoint 4,096-token FineMath windows.

\begin{figure}[ht]
\centering
\includegraphics[width=0.94\textwidth]{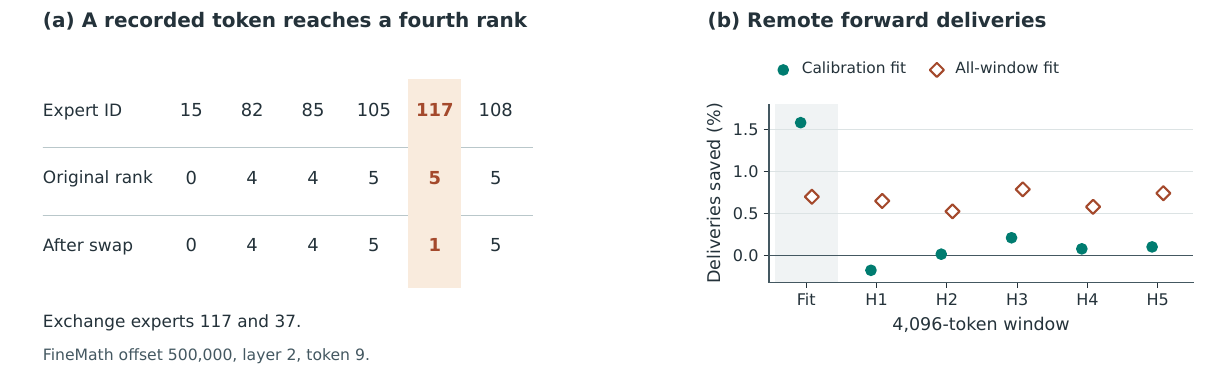}
\caption{Exchanging experts 117 and 37 sends one token to a fourth GPU
(left). Intact groups preserve the cap (right). We fit on one window or
all six and count remote sends. H1--H5 are held out for the first fit.}
\label{fig:device-cap}
\end{figure}

All $8!$ permutations of intact groups satisfy the cap on any such input.
For the 1,449,984 observed token--layer pairs they were the only feasible
layouts in each layer (Figure~\ref{fig:device-cap}). We constrained
co-selected experts to at most three ranks. A case split ruled out every
group split under the capacity constraint. An independent checker verified
each elimination from the raw routes.

Permuting groups preserves peak rows but can change traffic. We assigned
512 consecutive tokens per source rank and counted one send per remote
destination per token. The best fit on all six windows saved 25,267 of
3,796,399 sends (0.67\%). A fit on the first saved 0.048\% on the other five.

Relaxing the cap let up to 204 of 4,096 calibration tokens per layer
reach a fourth GPU. We chose the best of 560 same-slot swaps per layer,
keeping the native map if none reduced peak rows. The sum of layer peaks
fell 1.71\% on calibration. On the other five windows it rose 0.16\%,
sends rose 1.28\%, and 4.14\% of token--layer pairs visited a fourth GPU.

\clearpage
\section{Reproducing the DeepSeek-V2 236B backward pass}
\label{sec:repeat236}

\subsection{A single-node change in addition order}

What if the gradients already differ at clipping? We ran DeepSeek-V2
Base (236B) in one Hugging Face process, with
layers split across eight A100s on one node. Both placements reduced
FP32 per-parameter norms in the original logical order. This isolates
changes upstream of clipping.

We started twice from the same checkpoint after one AdamW step and
replayed the same 4,096 FineMath tokens at the original placement.
All 235,741,434,880 BF16 gradient elements matched. We then moved 448
experts and their optimizer state to neighboring GPUs. The forward logits,
expert selections and routing weights still matched. Before clipping,
however, 84.67\% of the gradient elements differed (Table~\ref{tab:base-warm}).
The difference had 1.225\% of the reference gradient's $L_2$ norm.
Even the best scalar correction left a 1.153\% residual (cosine similarity
0.999934). No change to a single clipping multiplier could recover the
original vector.

\paragraph{The first differing sum.}
In the final decoder block (layer~59), four gradients meet at the MoE
input. All four tensors matched across layouts. Let $u$ and $g$ denote
the shared expert's up- and gate-projection contributions, $e$ the
routed experts' contribution and $r$ the router's. With $\oplus$ denoting
elementwise BF16 addition, the two observed sums were
\[
\begin{aligned}
  x_{\mathrm{home}}' &= ((u \oplus g) \oplus e) \oplus r,\\
  x_{\mathrm{moved}}' &= ((u \oplus g) \oplus r) \oplus e.
\end{aligned}
\]
Exchanging the last two additions changed 4,642,305 of 20,971,520
elements (22.14\%, relative $L_2$ difference 0.241\%). All 484 expert
and router parameter gradients in block~59 still matched. The preceding
RMSNorm weight gradient differed at 2,733 of 5,120 positions. By
block~58, all 493 parameter gradients contained a difference.

\paragraph{Changing the order in both directions.}
On the original GPUs, imposing the second sum reproduced the input
gradient and RMSNorm weight gradient of the migrated run. With the experts still on their new GPUs,
we used an autograd hook in each of the 56 affected layers to impose
the first sum. This changed the sum in 55 of those layers and recovered
every parameter gradient without changing expert calls or communication
volume.

A higher-precision sum gives a different answer. We replayed the four
recorded tensors from layer~59 on an A100, adding in FP32 and rounding
once to BF16. Both orders agreed with each other but differed from the
reference BF16 result at 7,227,205 positions (34.46\%).

\begin{table}[ht]
\centering\footnotesize
\setlength{\tabcolsep}{5.5pt}
\caption{DeepSeek-V2 Base, step~2 on the first allocation. The first three
columns compare gradients with the original layout. Norms and multipliers
are absolute. The last two columns count tensors with at least one changed
element, separately for BF16 weights and for each FP32 state variable
(master, first moment and second moment).}
\label{tab:base-warm}
\begin{tabular}{@{}lrrrrrrr@{}}
\toprule
& \multicolumn{5}{c}{Backward (29,102 tensors, 235.7B BF16 elements)}
& \multicolumn{2}{c}{Step-2 AdamW (29,102 tensors)} \\
\cmidrule(lr){2-6}\cmidrule(l){7-8}
Configuration & \shortstack[r]{Changed\\Tensors} & \shortstack[r]{Changed\\Elem.} & \shortstack[r]{Rel.\ $L_2$\\Error} & \shortstack[r]{Global\\Norm} & \shortstack[r]{Clip\\Mult.}
& \shortstack[r]{BF16\\Weights} & \shortstack[r]{FP32\\State} \\
\midrule
Original (repeated) & 0 & 0.00\% & 0.000\% & 3.504807 & 0.285322 & --- & --- \\
Migrated$^\dagger$ & 28,616 & 84.67\% & 1.225\% & 3.519061 & 0.284167 & 28,861 & 29,102 \\
\textbf{Restored order}$^\dagger$ & \textbf{0} & \textbf{0.00\%} & \textbf{0.000\%} & \textbf{3.504807} & \textbf{0.285322} & \textbf{0} & \textbf{0} \\
\bottomrule
\end{tabular}\par
\vspace{3pt}
\begin{minipage}{0.95\textwidth}\footnotesize\raggedright
$^\dagger$The migrated run timed out after 29,059 tensors. We completed
the remaining 43 from saved state. For restored order we replayed all
29,102 tensors individually on their assigned GPUs. Dashes denote the
reference update.
\end{minipage}
\end{table}

\paragraph{Effect on the second AdamW update.}
Without the repair, 28,861 of 29,102 BF16 weight tensors and all FP32
masters and moments differed. Among the 448 moved experts, 37,638,656
of 10,569,646,080 BF16 weights changed relative to the reference
(0.356\%). The $L_2$ distance between the two resulting weight vectors
was 0.00571\% of the original placement's post-update weight norm,
but 8.48\% of the norm of its step-2 update on those same experts.

The multiplier also carried the difference beyond the affected
gradients. For 462 tensors, both the GPU and the raw gradient stayed
fixed. Changing only the multiplier reproduced the differences in
461 BF16 weight tensors and all 462 FP32 masters and moments. Conversely,
for the RMSNorm in layer~59, all four pairings of the two gradients and
multipliers gave the same BF16 weights. Three pairings changed the FP32
state relative to the reference (Table~\ref{tab:rms-adam}).

\subsection{Repeating the migrated layout on a second allocation}
On another eight-A100 node, we repeated the migration in
Table~\ref{tab:base-warm} with the same checkpoint and 4,096 tokens.
Our timing protocol required both untreated controls to match the
archived migration. The first warm-up matched the loss but differed in
1,501 of 29,102 gradient tensors. We kept this failed attempt and ran
two complete series to investigate.

\paragraph{Three ways to run the migrated model.}
A lets autograd sum the branches. B copies the four operands in each
of the 56 affected layers and returns autograd's sum. C records the same
operands and returns $((u\oplus g)\oplus e)\oplus r$ in BF16.
In each series, both original-layout runs matched the archived original
gradients. All seven A and seven B passes agreed with each other and
differed from the original in 28,616 tensors. All eight C passes matched
the original, including warm-up and a final untimed check.

\paragraph{A one-layer intervention.}
Each series also included two untimed controls. Imposing
$((u\oplus g)\oplus r)\oplus e$ in all 56 layers reproduced A.
Exchanging only the last two terms at layer~4 reproduced the archived
untreated migration. All four inputs and the returned gradient agreed
above layer~4. At layer~4 the inputs agreed but the returned gradient
changed. The differences comprised nine tensors in layer~4, 493 in each
of layers~1--3, twelve in layer~0 and one embedding tensor, accounting
for all 1,501. This single swap reproduces the earlier migrated result.

\paragraph{Checking the original update.}
The final C pass of each series matched the FP32 norm and multiplier
in Table~\ref{tab:base-warm} bit for bit. We replayed AdamW step~2 offline from the warm
state with these gradients. All BF16 weights, FP32 masters, moments and
step counters matched in both replays. All 16 C passes used one batch.

\begin{table}[ht]
\centering\small
\caption{Single-node 236B diagnostics. Each row averages six timed passes
on one batch. Install and remove refer to hooks. The last column spans
installation through removal. The timer excludes hashing and AdamW.}
\label{tab:repeat-phases}
\begin{tabular}{@{}llrrrrr@{}}\toprule
Host placement & Arm & Install (ms) & Forward (s) & Backward (s) & Remove (ms) & Elapsed (s) \\
\midrule
Default & A & 0.002 & 5.672 & 126.793 & 0.006 & 132.465 \\
        & B & 2.485 & 5.900 & 108.234 & 0.767 & 114.138 \\
        & C & 2.670 & 6.334 & 121.924 & 1.028 & 128.262 \\
\midrule
Pinned & A & 0.008 & 5.637 & 108.600 & 0.005 & 114.237 \\
       & B & 6.105 & 6.056 & 124.024 & 1.007 & 130.086 \\
       & C & 5.697 & 6.044 & 112.171 & 1.111 & 118.221 \\
\bottomrule
\end{tabular}
\end{table}

\begin{table}[ht]
\centering\small
\caption{Diagnostic backward differences in seconds. Positive values
mean the first arm took longer. We average the two passes per arm within
each cycle before subtraction. The orders were \texttt{ABCCBA},
\texttt{BCAACB} and \texttt{CABBAC} after one warm-up per arm.}
\label{tab:repeat-times}
\begin{tabular}{@{}llrrrr@{}}\toprule
Host placement & Difference & Cycle 1 & Cycle 2 & Cycle 3 & Mean \\
\midrule
Default & Capture (B$-$A) & $-20.285$ & $-19.590$ & $-15.800$ & $-18.558$ \\
        & Reorder (C$-$B) & $+28.074$ & $-6.423$ & $+19.417$ & $+13.689$ \\
        & Both (C$-$A) & $+7.789$ & $-26.014$ & $+3.617$ & $-4.869$ \\
\midrule
Pinned & Capture (B$-$A) & $-8.605$ & $+25.157$ & $+29.718$ & $+15.423$ \\
       & Reorder (C$-$B) & $-19.069$ & $-6.394$ & $-10.096$ & $-11.853$ \\
       & Both (C$-$A) & $-27.674$ & $+18.763$ & $+19.622$ & $+3.570$ \\
\bottomrule
\end{tabular}
\end{table}

\paragraph{What can we infer about cost?}
Backward includes eight-GPU synchronization and synchronous host offload.
For the second series we pinned each autograd worker to a core near its
GPU and first touched its host buffers there before timing. A and B
passed the prespecified same-node check against the first series' A.
Neither matched the archived migration. C$-$A changed sign within
each series. Its mean shifted from $-4.869$ to $+3.570$\,s
(Table~\ref{tab:repeat-times}). We keep the series separate. Hook
installation and removal exclude the work hooks do during backward.
We cannot isolate that work from transfers and scheduling, and we
did not time a full optimizer step.

\paragraph{Fused graphs.}
The 16-GPU V2-Lite test in Section~A checks the branch operands before
RMSNorm backward. The distributed 236B test in Section~F checks full
parameter gradients with fused token permutation and grouped GEMMs.
Inferring the order of additions inside a fused backward kernel would
require access to its partial sums.

\clearpage
\section{DeepSeek-V2 Base on 64 A100s}
\label{sec:distributed}
\subsection{Cross-node exchanges and the clipping intervention}

\paragraph{Reference and inputs.}
We loaded 235,741,434,880 parameters from 55 BF16 shards. Each of the
four pipeline stages runs 15 layers. The first layer is dense. Each of
the other 59 has 160 routed experts. The router uses an FP32 projection
and softmax, scores each group by its maximum and selects six experts
from at most three of eight logical groups. We replicate the down
projections in multi-head latent attention and recompute full layers
during backward. Expert tensor and expert data parallelism both have
degree one. The reference is the same Megatron Core build on the same
allocation with the original placement.

The first AdamW update used two 2,048-token sequences starting at FineMath
offset 2,500,000. We saved weights, masters, moments and counters and
restored them before each branch. Subsequent updates used two 4,096-token
sequences per step starting at offset 2,504,096. AdamW used a learning
rate of $10^{-5}$, $(\beta_1,\beta_2)=(0.9,0.95)$, $\epsilon=10^{-8}$,
weight decay 0.1 and clipping at 1.0. The initial states after warm-up
differed across allocations. All paired comparisons stay within one
allocation.

\paragraph{Selecting and checking a layout.}
Using only the first forward pass, we considered same-slot swaps across
nodes that decreased the sum of squared loads. We prioritized the more
heavily loaded rank and then the largest decrease, allowing each rank
one exchange per layer. We mapped tensors back to logical expert IDs
and compared SHA-256 digests of all bytes. Each pre-clipping probe
covers 24,688 FP32 gradient shards after distributed reduction.
Each state check covers 30,432 BF16 tensors and 24,688 shards for each
of the masters and two moments, including replicas. We checked counters
separately. A differing shard counts once regardless of its size.

\paragraph{Three allocations.}
The timing allocation exchanged 458 pairs. Translating row addresses
alone shifted the norm at update~3 from 1.753272772 to 1.753272891,
lowering the multiplier from 0.570361614 to 0.570361555. In a separate
456-pair run a one-ULP change in norm left the applied multiplier
unchanged. Artificially decreasing that multiplier by one ULP changed
95,159 assignments at update~4. This measured sensitivity to an imposed
perturbation.

For the reciprocal intervention (Table~3 in the main paper), we fitted
458 pairs anew and ran the native reference through update~25. We
restarted and stopped the moved run at the first difference in the
actual scaling argument, at update~2. We audited six branches through
update~4, including a native repeat. We overrode the argument in both
scaling calls only at update~2. The two natural multipliers gave different
values in 22,808 master shards and all 24,688 shards of each moment.
At update~3 the logical top-six sets differed on 65,551 of 483,328
token--layer pairs. Of the 8,192 token positions, 7,976 changed sets
in at least one layer. We compared sets before translating physical
addresses. The loss was 0.476129115 with the original multiplier and
0.476565033 with the moved one, regardless of placement.

\begin{table}[ht]
\centering\small
\caption{Cross-node timing on the first allocation. Each round restores
the same state and reuses the same batches. Step times average the
maximum over ranks at each update. Elapsed times take the maximum over
ranks for the entire interval including entry and return, before fitting
and registration charges. These two operations on rank times need not
give the same per-step estimate.}
\label{tab:crossnode}
\setlength{\tabcolsep}{6pt}
\begin{tabular}{@{}lrrrrrrr@{}}
\toprule
& \multicolumn{4}{c}{Full optimizer step (ms)} &
\multicolumn{3}{c}{Elapsed time for 16 updates (s)} \\
\cmidrule(lr){2-5}\cmidrule(l){6-8}
Round & Original & Full return & Replay & Saved vs.\ full & Original & Full return & Replay\\
\midrule
1 & 2519.59 & 2668.54 & 2538.65 & 4.87\% & 40.271 & 44.023 & 41.980 \\
2 & 2529.46 & 2656.57 & 2525.09 & 4.95\% & 40.428 & 43.847 & 41.647 \\
3 & 2535.96 & 2657.29 & 2524.99 & 4.98\% & 40.552 & 43.875 & 41.734 \\
4 & 2515.10 & 2669.92 & 2516.58 & 5.74\% & 40.220 & 44.058 & 41.582 \\
\midrule
Pooled & 2525.03 & 2663.08 & 2526.33 & 5.14\% & 40.368 & 43.951 & 41.736 \\
\bottomrule
\end{tabular}
\end{table}

\paragraph{Counting bytes and time.}
Each of 916 experts carries $23{,}592{,}960\times14$ bytes of state and
returns 360 FP32 chunk sums per update. We count payloads once per sender
and exclude ordinary training traffic. The four orders were ODFR, DROF,
RFDO and FORD (O original, D direct migration, F full return, R replay).
We exclude D because its gradients differed. Replay took 40.362\,s
during residency and 41.736\,s including the moves. Fitting (8.66\,ms)
and registration (219.69\,ms) raised the total to 41.964\,s.
The warm-up update supplied the route counts.

\clearpage
\subsection{Diagnostic timings for smaller within-node swaps}
\label{sec:within}

\paragraph{Job status.}
All 64 ranks produced complete records, all eight launchers returned
zero and the parent job completed. The platform nevertheless marked
six of eight worker pods failed. The cause is unknown. We retain
these measurements only as diagnostics and exclude them from Figure~3
and the cross-node comparison.

\paragraph{A separate placement decision.}
We retained each node's logical experts and the two-node EP groups.
We still dispatched tokens across nodes. Windows A and B start at
FineMath token offsets 3,300,000 and 5,500,000. Each contains 132
batches of 8,192 tokens. The windows are disjoint. Within a window,
shorter runs use prefixes of the longer runs. No tokens after the
four calibration batches enter the placement decision.

We allowed up to two same-slot swaps per layer within a node. On
the four calibration batches, each candidate had to lower the busier
GPU's load in at least three batches, save at least 32 assignments
per batch on average and add at most 48 in any one batch. We required
the layer peak to fall by at least 32 assignments on average and by
at least 1\% when we summed counts over the four batches before taking
the peak. Otherwise we kept the layer in place.

Window A selected 84 pairs in 45 layers (51.68\,GiB each way).
Window B selected 58 in 33 layers (35.68\,GiB each way). Summing
these per-layer peaks, the fitted maps reduced calibration load by
2.812\% and 1.663\%. On the first three resident batches we recomputed
both layouts' peaks from the same per-batch routes. The reductions were
1.779\%, 1.674\% and 0.488\% on A and $-0.171\%$, 0.709\% and 0.888\%
on B. These counts cover only the three probe batches.

\paragraph{Matched intervals.}
We restored the same state after the warm-up step before every episode.
Both layouts trained through the four calibration updates and $W$
resident updates. Only the moved run collected calibration counts,
fitted and registered the layout, moved the experts, replayed the
native reduction, returned the experts and removed the hooks.
We timed this entire interval with profiling off, including all slow
steps and first-use costs. The reported time is the maximum synchronized
wall time over 64 ranks. Loading the inputs, restoring the common state
and computing validation digests took place outside the interval.

\begin{table}[ht]
\centering\small
\caption{Diagnostic within-node swaps. Left, mean episode times in seconds
and time saved as a percentage of original time. Right, resident step
times in ms. Each row comprises two windows and two orders per window.
O denotes the original placement and R the moved layout with replay.
The slowest step is the largest over the four episodes of that method.}
\label{tab:within}
\setlength{\tabcolsep}{5pt}
\begin{tabular}{@{}lrrrrrrrrrr@{}}
\toprule
&\multicolumn{2}{c}{Episode (s)} & \multicolumn{3}{c}{Episode time saved} & &
\multicolumn{2}{c}{Mean step} &\multicolumn{2}{c}{Slowest step} \\
\cmidrule(lr){2-3}\cmidrule(lr){4-6}\cmidrule(lr){8-9}\cmidrule(l){10-11}
$W$ & O & R & A & B & Pooled & R wins & O & R & O & R \\
\midrule
16  & 51.040 & 51.783 & $-1.783\%$ & $-1.131\%$ & $-1.457\%$ & 0/4 & 2551.0 & 2550.7 & 2840.4 & 2650.3\\
64  & 174.176 & 175.392 & $-1.181\%$ & $-0.219\%$ & $-0.698\%$ & 0/4 & 2565.9 & 2573.4 & 2755.8 & 2851.8\\
128 & 339.501 & 339.429 & $-0.317\%$ & $+0.358\%$ & $+0.021\%$ & 1/4 & 2579.3 & 2570.9 & 3005.7 & 2784.2\\
\bottomrule
\end{tabular}
\end{table}

\paragraph{Why the sign changes at 128 updates.}
For each row of Table~\ref{tab:within}, we divide the sum of paired
time differences by the sum of original times, using unrounded times.
At $W=128$ the mean saving during residency was 854.7\,ms. The rest
of the interval cost an extra 782.6\,ms, leaving 72.1\,ms. The median
paired saving was $-0.184\%$. The only win came on window B with the
original run first (341.881 vs.\ 338.947\,s). In reverse order the
original took 339.044\,s and replay took 339.543\,s. Omitting one
pair at a time measures the influence of each pair. The resulting
range is a sensitivity check on four observations.

\paragraph{Numerical and job status.}
Before timing, we ran the original placement twice and replay once
per window. Full gradient and state comparisons passed at updates
6--8, the first three after calibration. The 24 timed episodes contained
96 prefix and 1,664 resident updates. Every paired loss and norm
matched, as did the complete state after each return. We did not
collect full gradient digests at every timed step.

An earlier attempt failed a resource check before timing. The retry
passed the independent training checks but failed the requirement
that every pod complete successfully.